\documentclass[aps,prl,reprint,preprintnumbers,groupedaddress,nofootinbib,floatfix,superscriptaddress,nolongbibliography]{revtex4-2}
\usepackage{amsmath,amssymb,graphicx,xcolor}
\usepackage[protrusion=false]{microtype}
\usepackage[hidelinks]{hyperref}
\usepackage{xspace,etoolbox,orcidlink}
\newcommand{\neff}{\ensuremath{N_{\rm eff}}\xspace}
\newcommand{\yp}{\ensuremath{Y_{\rm P}}\xspace}
\newcommand{\MeV}{\ensuremath{{\rm MeV}}\xspace}
\newcommand{\orcid}[1]{\,\orcidlink{#1}}
\newcommand{\SuM}{Supplemental Material\xspace}
\newcommand{\phead}[1]{\textbf{\textit{#1.}}\ }
\begin{document}
\microtypesetup{expansion=false}
\preprint{CERN-TH-2026-381}
\title{How virtual tau leptons hide large primordial lepton flavor asymmetries}
\author{Maksym~Ovchynnikov\orcid{0000-0001-7002-5201}}
\email{maksym.ovchynnikov@cern.ch}
\affiliation{Theoretical Physics Department, CERN, 1 Esplanade des Particules, CH-1211 Geneva 23, Switzerland}
\hypersetup{pdftitle={How virtual tau leptons hide large primordial lepton flavor asymmetries},
 pdfauthor={Maksym Ovchynnikov}}

\begin{abstract}
Cosmological bounds on primordial lepton flavor asymmetries depend on how much survives until big bang nucleosynthesis (BBN). At MeV temperatures, oscillations redistribute lepton number among neutrino flavors. Electrons and positrons scatter electron neutrinos more strongly than muon and tau neutrinos, making this redistribution irreversible. We find that virtual tau leptons can dominate flavor-dependent refraction at these temperatures. For normal mass ordering, their one-loop contribution to neutrino self-refraction allows flavor conversion to prolong resonant mixing while collisions are frequent. Oscillations and collisions can nearly equalize the asymmetries, erasing most of them if their sum vanishes. As a result, BBN and cosmic microwave background bounds allow a broad range of previously excluded flavor compositions. Before their erasure, such asymmetries could have enhanced the resonant production of heavy sterile neutrino dark matter or altered the imprint of the QCD transition on primordial gravitational waves.
\end{abstract}

\maketitle

The baryon asymmetry per unit entropy is well measured at $9\times10^{-11}$~\cite{SPT-3G:2025bzu}. Lepton flavor asymmetries can be many orders of magnitude larger. They can reside in neutrinos, whose net densities are constrained only indirectly~\cite{Domcke:2025jiy}. Such asymmetries can arise in the Affleck-Dine mechanism, in decays of heavy neutrinos, and in reactions that violate lepton flavor~\cite{Akita:2025zvq,Gonzalez-Garcia:2009cza,Gu:2010dg,March-Russell:1999hpw,Mukaida:2021sgv,Domcke:2022uue}. Their cosmological implications range from dark matter production to the nature of the cosmic QCD transition. In particular, asymmetries $\gtrsim10^{-2}$ per unit entropy can enhance the resonant production of sterile neutrino dark matter with masses of tens of keV~\cite{Shi:1998km,Laine:2008pg,Akita:2025txo}. For suitable flavor ratios, asymmetries of order $0.1$ have been proposed to make the QCD transition first order~\cite{Gao:2021nwz}. Even if the QCD transition remains a crossover, such asymmetries can induce charged pion condensation~\cite{DiClemente:2025awt,Formaggio:2026zss,Vovchenko:2020crk,Ferreira:2025zeu}. The condensate changes the equation of state of the plasma and can thus alter the spectrum of primordial gravitational waves at frequencies probed by pulsar timing arrays~\cite{Vovchenko:2020crk,Ferreira:2026uzi}.

In a plasma of Standard Model particles, the individual lepton flavor asymmetries remain nearly unchanged down to a photon temperature $T\simeq20\,\MeV$~\cite{Froustey:2024mgf,Domcke:2025jiy}. As the plasma cools further, neutrino oscillations redistribute lepton number among the three flavors while conserving the total~\cite{Savage:1990by,Abazajian:2002qx,Dolgov:2002ab,Wong:2002fa}. The surviving electron-neutrino asymmetry changes the neutron-to-proton ratio and hence the helium yield of big bang nucleosynthesis (BBN)~\cite{Pitrou:2018cgg}. Even when their sum vanishes, residual flavor asymmetries can increase the energy density of the cosmic neutrino background (C$\nu$B). Measurements of the cosmic microwave background (CMB) constrain this density through the effective number of neutrino species \neff~\cite{Escudero:2022okz,Domcke:2025jiy}.

Translating these observations into bounds on the primordial asymmetries requires tracing their evolution from the onset of oscillations to BBN. How closely the three asymmetries approach equality depends on their initial ratios~\cite{Pastor:2008ti,Mangano:2011ip,Castorina:2012md,Johns:2016enc,Barenboim:2016shh}. Earlier calculations found substantial residual electron-neutrino asymmetries for most ratios~\cite{Froustey:2024mgf,Domcke:2025lzg,Domcke:2025jiy}. In these calculations, the observed helium abundance confines large primordial asymmetries to narrow bands in flavor space. Two recent studies showed that refraction on net electron and muon densities delays flavor conversion and shifts these bands~\cite{Tran:2026pme,Froustey:2026khi}. For normal mass ordering, this effect largely closes the band of equal and opposite muon and tau asymmetries, restricting the production of sterile neutrino dark matter through mixing with muon neutrinos~\cite{Tran:2026pme}.

\begin{figure*}[t!]
\centering
\includegraphics{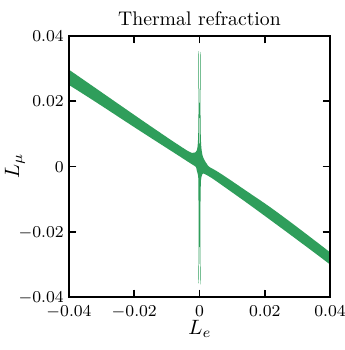}\hfill
\includegraphics{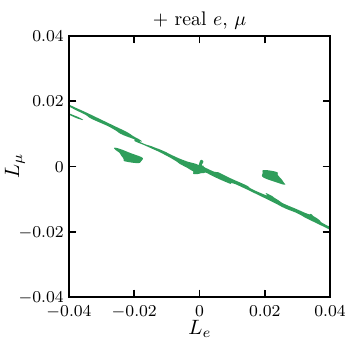}\hfill
\includegraphics{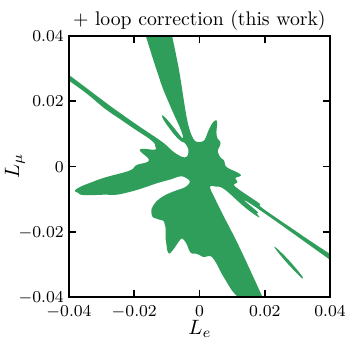}
\caption{Green shading indicates where interpolation gives agreement with the bounds $0.2432\leq Y_{\rm P}\leq0.2484$~\cite{Aver:2026dxv,Yeh:2026pil} and $2.57\leq N_{\rm eff}\leq3.29$~\cite{SPT-3G:2025bzu,Tristram:2025you} for normal ordering and $L_\tau=-L_e-L_\mu$. The first two panels assume a uniform gas. The right panel includes the loop correction and spatial evolution.}
\label{fig:helium}
\end{figure*}

In this paper, we show that virtual tau leptons can dominate flavor-dependent refraction at photon temperatures of a few MeV, long after real taus have disappeared from the plasma. As oscillations redistribute the asymmetries, they modify the one-loop potential from neutrino self-refraction. For normal mass ordering, the resulting phase shift can offset the growing contribution from neutrino masses as the Universe cools. This prolongs resonant mixing while collisions are frequent. The loop correction restores the band of equal and opposite muon and tau asymmetries and opens a broad region of flavor space excluded by earlier calculations (Fig.~\ref{fig:helium}). Large muon asymmetries can enhance the resonant production of sterile neutrino dark matter. For other flavor ratios, we find asymmetries large enough to induce charged pion condensation while satisfying both the BBN and CMB bounds.

The \SuM (SuM) derives the evolution equations, describes flavor conversion in three dimensions, and presents the cosmological bounds and numerical tests.

\phead{Evolution of the asymmetries} Let $s$ denote the entropy density and $n_\alpha$ and $n_{\bar\alpha}$ the number densities of leptons and antileptons of flavor $\alpha=e,\mu,\tau$, including neutrinos. Before oscillations, the asymmetries are $L_\alpha=(n_\alpha-n_{\bar\alpha})/s$.

Neutrino oscillations and collisions conserve total lepton number. After muons disappear, charge neutrality requires a small excess of electrons over positrons. If the total lepton number vanishes, flavor equilibration leaves only a tiny asymmetry in each neutrino flavor. In standard cosmology, this case allows the largest initial $|L_\alpha|$ compatible with BBN~\cite{Froustey:2024mgf,Domcke:2025lzg,Domcke:2025jiy}. Therefore, we set $L_e+L_\mu+L_\tau=0$ initially and calculate how much of each asymmetry survives until BBN.

Oscillations can temporarily equalize the net densities of the three neutrino flavors. The imbalance can return if the flavor amplitudes remain coherent. We follow both the populations and the relative phases. At each physical momentum $p$, the neutrino density matrix $\varrho_p$ and the transposed antineutrino density matrix $\bar\varrho_p$ give the flavor occupations on their diagonals. The off-diagonal entries give the coherences between flavor amplitudes~\cite{Sigl:1993ctk}. Integrating the difference between the two density matrices over momentum gives the asymmetry matrix
\begin{equation}
{\cal A}=\int\! d\Gamma\,(\varrho_p-\bar\varrho_p),\qquad d\Gamma=\frac{d^3p}{(2\pi)^3}.
\label{eq:Adef}
\end{equation}
The diagonal element $\mathcal A_{\alpha\alpha}=n_{\nu_\alpha}-n_{\bar\nu_\alpha}$ gives the net neutrino density of flavor $\alpha$. We express it per unit initial comoving entropy as $L_{\nu_\alpha}=a^3{\cal A}_{\alpha\alpha}/(a_i^3s_i)$, where $a$ is the scale factor and $i$ denotes the initial time.

In coherent forward scattering, the scattered wave interferes with the incident wave and shifts its phase. In a uniform, isotropic gas, forward scattering on neutrinos at tree level adds $\sqrt2G_F{\cal A}$ to the Hamiltonian, where $G_F$ is the Fermi constant. This term rotates each momentum mode rapidly about ${\cal A}$ but drops out of the evolution of ${\cal A}$ itself since $[{\cal A},{\cal A}]=0$. The tau loop shifts the energy of $\nu_\tau$ relative to $\nu_e$ and $\nu_\mu$. Its potential can rotate $\mathcal A$ even though its coefficient is only $2.6\times10^{-6}$ of the value at tree level. We average the quantum kinetic equations (QKEs) over the rapid rotation about $\mathcal A$ and follow the slow evolution of ${\cal A}$ and the occupations at each momentum (adiabatic transfer of averaged oscillations, ATAO)~\cite{Froustey:2020mcq,Froustey:2021azz}.

Neutrino masses and thermal refraction give momentum-dependent phase shifts. The potential from net particle densities also changes as oscillations redistribute the asymmetries. Integrating the difference of the two QKEs over momentum gives~\cite{Froustey:2021azz}
\begin{equation}
i(\partial_t+3H)\mathcal A
=\int\!d\Gamma\,[\Omega_p,\varrho_p+\bar\varrho_p]+[V,\mathcal A]+i\mathcal C.
\label{eq:A}
\end{equation}
Here, $H=\dot a/a$ is the Hubble rate and $\mathcal C$ is the integrated difference of the collision terms. The mass-squared matrix $M^2$ and thermal potential of the $e^\pm$ and $\mu^\pm$ pairs enter through $\Omega_p=M^2/(2p)+\Omega_p^{\rm th}$. With our convention for antineutrinos, $\Omega_p$ enters the two QKEs with opposite signs, so their difference involves the sum $\varrho_p+\bar\varrho_p$.

The momentum-independent potential $V$ includes refraction on the net electron and muon densities and the loop correction to neutrino self-refraction. We neglect the proton charge in the initial asymmetries but include the compensating electron excess in $V$.

To leading order in ATAO, the density matrices commute with $\mathcal A$. The commutators in Eq.~\eqref{eq:A} conserve both the total comoving asymmetry $a^3{\rm tr}\,\mathcal A$ and the squared magnitude of the comoving asymmetry matrix $a^6{\rm tr}(\mathcal A^2)=a^6\sum_{\alpha,\beta}|\mathcal A_{\alpha\beta}|^2$. Therefore, oscillations can convert a difference in flavor populations into coherence and back again.

Collisions with electrons and positrons conserve the net number of neutrinos of each flavor. However, they damp the coherences $\mathcal A_{e\mu}$ and $\mathcal A_{e\tau}$ at a rate $D$ because $\nu_e$ scatters more strongly than $\nu_\mu$ and $\nu_\tau$. For small asymmetries and thermal spectra, averaging over momentum gives $D\simeq1.3\,G_F^2T^5$~\cite{Dolgov:2002ab,Dolgov:2002wy}. The loss of phase information makes flavor redistribution irreversible. The resulting loss rate is
\begin{equation}
(\partial_t+6H)\,{\rm tr}({\cal A}^2)=-4D\left(|{\cal A}_{e\mu}|^2+|{\cal A}_{e\tau}|^2\right).
\label{eq:loss}
\end{equation}
Above $T\simeq1.4\,\MeV$, $D$ exceeds the Hubble rate. Even then, the right-hand side vanishes if $\mathcal A$ is diagonal or if only $\nu_\mu$ and $\nu_\tau$ are coherent. Efficient erasure requires large coherences involving $\nu_e$ while collisions are frequent.

\begin{figure}[t!]
\centering
\includegraphics[width=\columnwidth]{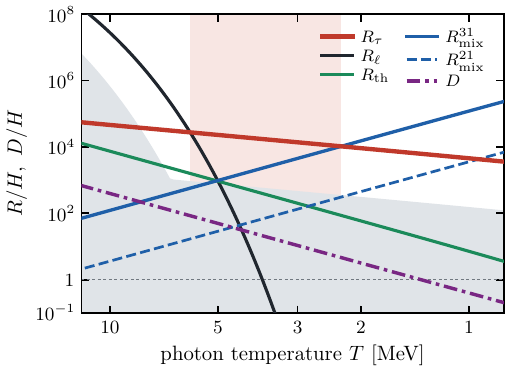}
\caption{Phase frequencies [Eq.~\eqref{eq:rate}] and damping rate $D$ [Eq.~\eqref{eq:loss}] in units of the Hubble rate $H$ for $|\Delta n_\nu|/s=0.01$. The dotted line marks equality with $H$. Red shading marks the interval where $R_\tau$ dominates. The gray band extends to the largest subleading contribution.}
\label{fig:rates}
\end{figure}

\phead{Flavor-dependent effects} To see how $\mathcal A_{\tau e}$ grows, we first neglect mixing with $\nu_\mu$. For thermal spectra and small asymmetries, the $\tau e$ component of Eq.~\eqref{eq:A} gives
\begin{equation}
\begin{aligned}
i(\partial_t+3H)\mathcal A_{\tau e}
 &= S_{\tau e}+(r_{\tau e}-iD)\mathcal A_{\tau e},\\
r_{\tau e}&=r_{\rm mix}+r_{\rm th}+r_\ell+r_\tau,\\
S_{\tau e}&=\frac{9(M^2)_{\tau e}}{2\pi^2T^4}
 \big(\mathcal A_{ee}^2-\mathcal A_{\tau\tau}^2\big).
\end{aligned}
\label{eq:coherence}
\end{equation}
The off-diagonal mass term $(M^2)_{\tau e}$ generates coherence through the source $S_{\tau e}$. The phase evolves at the signed frequency $r_{\tau e}$, and collisions damp its amplitude at rate $D$. In the sum $\varrho_p+\bar\varrho_p$ in Eq.~\eqref{eq:A}, the terms linear in the chemical potentials cancel. Therefore, the leading flavor dependence of $S_{\tau e}$ is quadratic in the asymmetries (Secs.~\ref{S-sec:rates} and~\ref{S-sec:signed} of the SuM).

The diagonal mass terms give $r_{\rm mix}$. Thermal refraction, net electron and muon densities, and the tau loop shift the frequency by $r_{\rm th}$, $r_\ell$, and $r_\tau$, respectively. When the phase changes rapidly, contributions from the source at different times tend to cancel. At resonance, the signed frequencies for this pair sum to zero. Successive contributions add in phase, so the coherence can grow despite damping.

To compare the strengths of these effects, we evaluate the magnitude $R$ of each contribution separately, using different pairs of states. For thermal spectra with net densities $\Delta n_\nu$, $-\Delta n_\nu$, and zero, we find to leading order in the asymmetries (Sec.~\ref{S-sec:effects} of the SuM)
\begin{equation}
\begin{alignedat}{2}
 &\text{Vacuum mixing} &\; R_{\rm mix}^{ij} &= \frac{9|\Delta m^2_{ij}|}{2\pi^2T^4}\,|\Delta n_\nu| ,\\
 &\text{Thermal }e^\pm\text{ pairs} & R_{\rm th} &= \frac{18\sqrt2\,G_F(\rho_e+\mathcal P_e)}{m_W^2 T^2}\,|\Delta n_\nu| ,\\
 &\text{Net }e,\mu\text{ densities} & R_\ell &= \sqrt2\,G_F|\Delta n_\mu| ,\\
 &\text{Tau loop correction} & R_\tau &= \frac{G_F^2m_\tau^2}{\pi^2}\,|\Delta n_\nu| .
\end{alignedat}
\label{eq:rate}
\end{equation}
Here, $\Delta m^2_{ij}=m_i^2-m_j^2$ and $m_W$ is the $W$ mass. Thermal refraction depends on the enthalpy density $\rho_e+\mathcal P_e$ of the electron-positron gas~\cite{Froustey:2020mcq}. We evaluate the net density of charged muons, $\Delta n_\mu=n_{\mu^-}-n_{\mu^+}$, in chemical equilibrium.

\begin{figure}[t!]
\centering
\includegraphics[width=\columnwidth]{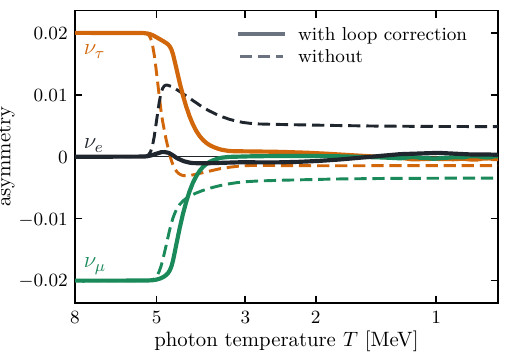}
\caption{Net electron (black), muon (green), and tau (orange) neutrino densities per unit initial comoving entropy for normal ordering in a uniform gas. Solid and dashed curves include and omit the loop correction, respectively. Initially, $L_e=0$ and $L_\tau=-L_\mu\simeq0.02$.}
\label{fig:example}
\end{figure}

The $W$ couples each neutrino to its charged partner. The loop correction grows with the squared mass of this lepton~\cite{Botella:1986wy,Langacker:1992xk}, so the tau contribution dominates. For tau mass $m_\tau$ and projector $P_\tau$ onto $\nu_\tau$, we obtain~\cite{Mirizzi:2009td}
\begin{equation}
 V_\tau=-\frac{G_F^2m_\tau^2}{\pi^2}
 \left[\{P_\tau,\mathcal A\}
 +(\mathrm{tr}\,\mathcal A-\mathcal A_{\tau\tau})P_\tau\right].
 \label{eq:Vtau}
\end{equation}
With $\nu_\mu$ as a spectator and $\mathrm{tr}\,\mathcal A=0$, the $\tau e$ element of $[V_\tau,\mathcal A]$ gives $r_\tau=-G_F^2m_\tau^2\mathcal A_{ee}/\pi^2$ in Eq.~\eqref{eq:coherence}. Its magnitude equals $R_\tau$ for $\mathcal A_{ee}=\Delta n_\nu$. Conversion of $\nu_\tau$ into $\nu_e$ changes $\mathcal A_{ee}$ and shifts the resonance. In the numerical solutions, we also include the smaller contribution from virtual muons.

\begin{samepage}
Fig.~\ref{fig:rates} compares the frequencies in Eq.~\eqref{eq:rate} with the damping rate $D$ in Eq.~\eqref{eq:loss} before oscillations begin. For $L_e=-L_\mu\simeq0.01$ and $L_\tau=0$, we show the thermal (green) and tau loop (red) contributions to the $e$-$\tau$ splitting. For $L_\mu=-L_\tau\simeq0.01$ and $L_e=0$, we show the $\mu$-$\tau$ splitting from net electron and muon densities (black). For vacuum mixing (blue), mass eigenstates $i$ and $j$ have net densities $0.01s$ and zero, respectively.\par
\end{samepage}

From 1 to $10\,\MeV$, each term in the gray band contributes at most about $3.4\%$ of the largest phase frequency (Sec.~\ref{S-sec:ranking} of the SuM).

As muons disappear, $R_\ell$ falls exponentially. For the densities in Fig.~\ref{fig:rates}, $R_\tau$ dominates below $6\,\MeV$ until $R_{\rm mix}^{31}$ overtakes it at
\begin{equation}
 T=\left(\frac{9|\Delta m^2_{31}|}{2G_F^2m_\tau^2}\right)^{1/4}\simeq2.3\,\MeV .
\label{eq:Tcross}
\end{equation}
To this order, the crossing is independent of $|\Delta n_\nu|$. Throughout this interval, $H<D\ll R_\tau$. The loop correction can shift the phase by many radians before collisions damp the coherence.\footnote{Both $R_\tau$ and $D$ scale as $G_F^2$. The large tau mass compensates for the small asymmetry, since $R_\tau/D\simeq0.37\,(|\Delta n_\nu|/s)(m_\tau/T)^2$.}

\phead{Erasure at resonance} For normal ordering ($\Delta m^2_{31}>0$), flavor conversion can itself generate the phase shift that prolongs the resonance. In Fig.~\ref{fig:example}, we follow a uniform gas with $L_e=0$ and $L_\tau=-L_\mu>0$. We start with thermal spectra and evolve all six distributions at each momentum with the full collision integrals.

For the initial composition of Fig.~\ref{fig:example}, the loop contribution to $r_{\tau e}$ is negligible because $\mathcal A_{ee}\simeq0$. The tau asymmetry makes the source in Eq.~\eqref{eq:coherence} nonzero. Electrons balancing the excess of positive muons raise the energy of $\nu_e$ relative to $\nu_\tau$. The resulting negative $r_\ell$ offsets the positive mass contribution.

As muons disappear, $r_\ell$ weakens. At fixed flavor composition, the mass term would soon dominate. Mixing transfers part of the positive tau asymmetry to the electron flavor. As $\mathcal A_{ee}$ grows, the negative phase shift from the tau loop can compensate for the increasing mass contribution. This prolongs the interval over which collisions erase the asymmetries.

Efficient erasure in Fig.~\ref{fig:example} requires all three flavors. Conversion between $\nu_e$ and $\nu_\tau$ alone would conserve their combined positive asymmetry and leave the negative muon asymmetry intact. The $\nu_\tau$ component of the superposition formed at resonance also mixes strongly with $\nu_\mu$. This mixing generates coherence between $\nu_e$ and $\nu_\mu$.

The positive and negative asymmetries can cancel in the net electron neutrino density. In the loss rate of Eq.~\eqref{eq:loss}, the squared magnitudes of the two coherences add. This explains why the muon and tau asymmetries decrease rapidly even as the electron asymmetry passes through zero.

Without the loop correction, the electron asymmetry reaches a larger peak, but the resonance ends earlier. The asymmetries of $\nu_1$ and $\nu_2$ nearly equalize. The difference with $\nu_3$ decays slowly because this state contains little electron flavor.

The surviving fraction is the ratio of the final to the initial root-mean-square spread of the three flavor asymmetries. For identical initial compositions in a uniform gas, the loop correction reduces the median surviving fraction from $17\%$ to $3.6\%$ for normal ordering (Sec.~\ref{S-sec:survival} of the SuM). For inverted ordering ($\Delta m^2_{31}<0$), the mass and loop terms add in this example. The median changes little.

\phead{Spatial variations} The feedback that prolongs the resonance can destabilize a uniform neutrino gas. If two points in the plasma have slightly different electron neutrino asymmetries, the tau loop shifts the phase by different amounts. Conversion can begin earlier at one point and amplify the difference~\cite{Raffelt:2013rqa,Mangano:2014zda,Duan:2014gfa}.

As neutrinos stream through the plasma, they couple flavor evolution at different positions. The resulting flavor current shifts the oscillation frequency of a perturbation by an amount that depends on its wavelength. For a range of wavelengths, the feedback from the tau loop can drive exponential growth faster than collisions damp the perturbation (Sec.~\ref{S-sec:space} of the SuM).

Such variations can change how much asymmetry survives until BBN. The loss rate in Eq.~\eqref{eq:loss} depends on the squared magnitudes of the local coherences. Even when the coherences cancel in the spatial mean, their contributions to erasure add.

Neutrinos cross many wavelengths between collisions and undergo many oscillations within each wavelength. We evolve the flavor composition in three dimensions and take the occupation numbers in the local eigenbasis of $\mathcal A$ to be spatially uniform at each momentum.

The tau loop drives large spatial variations in flavor composition for many initial flavor ratios. For the initial asymmetries of Fig.~\ref{fig:example}, the relative root-mean-square variation of $\mathcal A$ stays below $0.5\%$ without the loop and reaches $32\%$ with it.

At a photon temperature of $4.6\,\MeV$, the electron neutrino asymmetry can have opposite signs just $10\,{\rm m}$ apart.

At $4.4\,\MeV$, faster local erasure accounts for about nine tenths of the additional loss of asymmetry relative to a uniform gas in this example. The rest comes from cancellation between regions.

\phead{BBN bounds} At weak freeze-out near $T=1\,\MeV$, an excess of $\nu_e$ favors the conversion of neutrons into protons and lowers the helium yield. We compute the helium mass fraction \yp with the evolving $\nu_e$ and $\bar\nu_e$ spectra. The CMB constrains the neutrino energy density through \neff. In Fig.~\ref{fig:helium}, we apply separate bounds on \yp and \neff~\cite{Aver:2026dxv,Yeh:2026pil,SPT-3G:2025bzu,Tristram:2025you}.

The first two panels of Fig.~\ref{fig:helium} show the allowed compositions in a uniform gas for normal ordering. Thermal refraction alone leaves two narrow allowed bands~\cite{Froustey:2024mgf,Domcke:2025lzg}. Refraction on net electron and muon densities largely closes the band near $L_e=0$ and shifts the diagonal band~\cite{Tran:2026pme,Froustey:2026khi}.

In a uniform gas, we evolve the same 72 flavor ratios with and without the loop at two initial amplitudes. The correction broadens the allowed range for all three choices of mixing parameters (Sec.~\ref{S-sec:comparison} of the SuM). Both the full and averaged equations identify compositions for which the loop correction restores agreement with BBN and the CMB (Sec.~\ref{S-sec:fullcompare} of the SuM).

The right panel of Fig.~\ref{fig:helium} shows that the allowed region remains broad when the flavor composition varies in space. We use the spatial means of the $\nu_e$ and $\bar\nu_e$ spectra in the neutron-proton conversion rates. Around $L_e=0$, the initial muon and tau asymmetries nearly cancel and the mechanism of Fig.~\ref{fig:example} can erase both.

For example, the loop raises $\yp$ from about $0.225$ to $0.245$ for $(L_e,L_\mu,L_\tau)\simeq(-0.005,-0.014,0.019)$ in both the uniform and three-dimensional calculations.

In all 37 pairs of uniform and spatial solutions, \neff differs by less than $0.01$ (Sec.~\ref{S-sec:spatialhelium} of the SuM). Spatial variations alter the $\nu_e$ and $\bar\nu_e$ spectra at neutron freeze-out and shift the boundary of the region allowed by BBN.

A $180^\circ$ rotation about the origin in Fig.~\ref{fig:helium} reverses all three initial flavor asymmetries. Even if $\nu_e$ and $\bar\nu_e$ simply interchange, the predicted helium abundance may agree with observations for only one sign. The observed interval for \yp extends more than twice as far below the standard BBN prediction as above it.

Refraction on the electrons that balance the proton charge also breaks this symmetry. In the right panel, opposite initial asymmetries can give $L_{\nu_e}$ the same sign at neutron freeze-out (Sec.~\ref{S-sec:opposites} of the SuM).

\phead{Implications} Long before erasure, large flavor asymmetries can affect the QCD transition. At these temperatures, real tau leptons have largely disappeared, so the tau asymmetry resides in neutrinos. Even for zero total lepton number, electrons and muons can have a large net charge that hadrons must balance. For $|L_e+L_\mu|=|L_\tau|\gtrsim0.1$, the magnitude of the pion chemical potential can reach the pion mass, inducing charged pion condensation~\cite{Vovchenko:2020crk,Ferreira:2025zeu}. A condensate can raise the speed of sound and alter the spectrum of primordial gravitational waves at frequencies probed by pulsar timing arrays~\cite{Ferreira:2026uzi}.

For normal ordering, we find a three-dimensional solution of the averaged equations that satisfies both bounds in Fig.~\ref{fig:helium} even above the threshold for charged pion condensation. For $|L_\tau|\simeq0.14$ before oscillations, we obtain $\neff\simeq3.09$ (Sec.~\ref{S-sec:precision} of the SuM). Erasure before neutrino decoupling transfers energy to the electromagnetic plasma and limits the increase in \neff.

Equal and opposite muon and tau asymmetries can enhance resonant production of sterile neutrino dark matter through mixing with $\nu_\mu$~\cite{Shi:1998km,Akita:2025txo}. The sign of $L_\mu$ determines whether the resonance occurs for neutrinos or antineutrinos.

For this flavor pattern and normal ordering, BBN and X-ray bounds previously restricted sterile neutrinos constituting all dark matter to masses below about $18\,{\rm keV}$~\cite{Tran:2026pme}. With the loop correction, our three-dimensional solution for $L_e=0$ and $L_\mu=-L_\tau\simeq-0.02$ satisfies both cosmological bounds. Such an asymmetry can lower the mixing angle required for the observed abundance and reduce the X-ray flux~\cite{Akita:2025txo}.

The origin of such large asymmetries is itself constrained. Electroweak sphalerons convert flavor asymmetries into baryon number even when baryon number minus total lepton number vanishes~\cite{March-Russell:1999hpw,Mukaida:2021sgv}. If the tau contribution dominates, $|L_\tau|\simeq3\times10^{-5}$ at sphaleron freeze-out near $130\,{\rm GeV}$ suffices to generate the observed baryon asymmetry. Larger asymmetries can arise later in decays of Q-balls formed in the Affleck-Dine mechanism~\cite{Kawasaki:2002hq,Akita:2025zvq}.

\phead{Conclusions} The one-loop contribution of the tau lepton to neutrino self-refraction depends on the evolving flavor asymmetries. For normal ordering, it can offset the phase shift from neutrino masses and prolong the resonance, giving collisions more time to erase the asymmetries. The same feedback can amplify spatial variations in flavor composition enough to alter the helium yield and shift the BBN bounds.

For vanishing total lepton number, efficient erasure makes a broad range of previously excluded flavor ratios compatible with BBN and the CMB. The allowed bands remain narrow for inverted ordering. For normal ordering, large asymmetries could have altered the QCD transition or enhanced the production of sterile neutrino dark matter long before their erasure.

\section*{Acknowledgements}
The author received support from the European Union's Horizon Europe research and innovation programme under the Marie Sk{\l}odowska-Curie grant agreement No.~101204216. The AI assistants Claude (Anthropic) and ChatGPT (OpenAI) were used for software development, numerical cross-checks, and editing. The author thanks Julien Froustey for useful discussions of Ref.~\cite{Froustey:2026khi}.

\AddToHook{env/thebibliography/begin}{\microtypesetup{expansion=true}}
\bibliography{refs}

\clearpage
\onecolumngrid
\begin{center}\textbf{\large Supplemental Material}\end{center}
\setcounter{equation}{0}
\setcounter{figure}{0}
\setcounter{table}{0}
\setcounter{section}{0}
\setcounter{secnumdepth}{1}
\renewcommand{\thesection}{S\arabic{section}}
\renewcommand{\theequation}{S\arabic{equation}}
\renewcommand{\thefigure}{S\arabic{figure}}
\renewcommand{\thetable}{S\arabic{table}}
\renewcommand{\theHsection}{S\arabic{section}}
\renewcommand{\theHequation}{S\arabic{equation}}
\renewcommand{\theHfigure}{S\arabic{figure}}
\renewcommand{\theHtable}{S\arabic{table}}

Section~\ref{S-sec:equations} describes how collisions erase lepton flavor asymmetries in an oscillating neutrino gas. Section~\ref{S-sec:effects} compares the phase shifts from neutrino masses and refraction at temperatures of a few MeV. Section~\ref{S-sec:crossings} shows how flavor conversion can prolong a resonance and accelerate erasure. Section~\ref{S-sec:space} explains how spatial variations in the neutrino flavor composition grow and separates local erasure from cancellation between regions. Section~\ref{S-sec:helium} relates the evolving spectra to the bounds from big bang nucleosynthesis (BBN) and the cosmic microwave background (CMB).

\setcounter{secnumdepth}{2}
\makeatletter
\def\p@subsection{}
\renewcommand{\subsection}{\@startsection{subsection}{2}{\z@}%
  {2.1ex plus .4ex minus .2ex}{1.1ex plus .2ex}%
  {\normalfont\normalsize\bfseries\raggedright}}
\setlength{\abovecaptionskip}{4pt plus 2pt minus 2pt}
\setlength{\textfloatsep}{14pt plus 2pt minus 4pt}
\makeatother
\renewcommand{\thesubsection}{\thesection.\arabic{subsection}}
\renewcommand{\theHsubsection}{\theHsection.\arabic{subsection}}

\section{Evolution equations}
\label{S-sec:equations}

Consider a plasma with equal and opposite tau and muon flavor charges, $L_\tau=-L_\mu>0$, and zero electron flavor charge, as in Fig.~\ref{fig:example} of the main text. Oscillations can equalize the three net neutrino densities. This equality may be temporary because the relative phases of the flavor amplitudes still depend on the original imbalance.

Electrons and positrons scatter $\nu_e$ more frequently than $\nu_\mu$ or $\nu_\tau$. These collisions damp the coherence between flavors and can make the redistribution of lepton number irreversible. We follow the populations and their relative phases in a uniform gas to derive the rate of erasure in Eq.~\eqref{S-eq:trace}.

\subsection{\texorpdfstring{Initial flavor charges and neutrino spectra}{Initial flavor charges and neutrino spectra}}
\label{S-sec:charges}

At physical momentum $p$, the neutrino density matrix $\varrho_p$ gives the flavor occupations on its diagonal and the coherences between flavor amplitudes off the diagonal. Transposing the antineutrino matrix $\bar\varrho_p$ makes it transform like $\varrho_p$ under flavor rotations. Their integrated difference defines the asymmetry matrix
\begin{equation}
{\cal A}=\int\! d\Gamma\,(\varrho_p-\bar\varrho_p),\qquad d\Gamma=\frac{d^3p}{(2\pi)^3}.
\label{S-eq:Adef}
\end{equation}
Each diagonal element $\mathcal A_{\alpha\alpha}=n_{\nu_\alpha}-n_{\bar\nu_\alpha}$ gives the net neutrino density of flavor $\alpha=e,\mu,\tau$. The trace sums the net densities over all flavors.

The initial lepton number of each flavor includes both the neutrinos and their charged partners. Let $n_\alpha$ and $n_{\bar\alpha}$ be the total lepton and antilepton number densities of that flavor, $a$ the scale factor, and $s$ the entropy density including the asymmetries. To remove the dilution due to expansion, we express the comoving charges per unit initial comoving entropy,
\begin{equation}
 L_\alpha=\left.\frac{n_\alpha-n_{\bar\alpha}}{s}\right|_{\rm i},\qquad
 L_{\nu_\alpha}(t)=\frac{a^3(t)\mathcal A_{\alpha\alpha}(t)}{a_{\rm i}^3s_{\rm i}} .
\label{S-eq:L}
\end{equation}
The subscript $\mathrm i$ refers to the plasma before appreciable flavor conversion. Oscillations redistribute lepton number among flavors while conserving the total. If the sum vanishes, equilibration can erase all three asymmetries. We consider $L_e+L_\mu+L_\tau=0$ and parametrize this plane by the amplitude $L_{\rm amp}=(2\sum_\alpha L_\alpha^2/3)^{1/2}$ and the angle $0\leq\theta<360^\circ$,
\begin{equation}
L_e=L_{\rm amp}\cos\theta,\qquad L_\mu=L_{\rm amp}\cos(\theta-120^\circ),\qquad L_\tau=L_{\rm amp}\cos(\theta-240^\circ).
\label{S-eq:theta}
\end{equation}
The initial composition of Fig.~\ref{fig:example} of the main text corresponds to $\theta=270^\circ$, for which $L_e=0$ and $L_\tau=-L_\mu>0$.

Weak collisions initially maintain Fermi-Dirac spectra at the photon temperature $T$. Pair creation and annihilation imply $\mu_{\bar\nu_\alpha}=-\mu_{\nu_\alpha}$~\cite{Froustey:2024mgf}. Electric neutrality requires $\Delta n_e+\Delta n_\mu=n_p$, where $\Delta n_\ell=n_{\ell^-}-n_{\ell^+}$ and $n_p$ is the proton density. The initial net density of neutrinos of flavor $\alpha$ is $sL_\alpha-\Delta n_\alpha$ with $\Delta n_\tau=0$. When the contribution of charged leptons is negligible, the Fermi-Dirac integral gives
\begin{equation}
 L_\alpha\simeq\frac{\mathcal A_{\alpha\alpha}}{s}
 =\frac{T^3}{6s}\left(\xi_\alpha+\frac{\xi_\alpha^3}{\pi^2}\right),\qquad
 \xi_\alpha=\frac{\mu_{\nu_\alpha}}{T}.
\label{S-eq:xi}
\end{equation}
For small chemical potentials and photon temperatures of a few MeV, $s/T^3\simeq4.72$ gives $L_\alpha\simeq\xi_\alpha/28.3$.

Collisions can heat the electromagnetic plasma as they erase the asymmetries. The photon temperature $T$ can rise, whereas $T_{\rm cm}\propto a^{-1}$ decreases monotonically. We set $T_{\rm cm}=T$ at $20\,\MeV$ unless stated otherwise. For the cosmological bounds, we normalize the charges in Eq.~\eqref{S-eq:L} to the equilibrium comoving entropy at $T_{\rm cm}=6\,\MeV$, before appreciable conversion. This normalization stays fixed throughout the evolution.

\subsection{\texorpdfstring{Mixing, refraction, and collisions}{Mixing, refraction, and collisions}}
\label{S-sec:kinetics}

Neutrinos of different momenta oscillate at different frequencies, and collisions redistribute energy among them. We evolve the neutrino and antineutrino spectra at each comoving momentum $q=ap$. For a uniform, isotropic gas, the quantum kinetic equations (QKEs) read~\cite{Sigl:1993ctk,Vlasenko:2013fja,Froustey:2021azz}
\begin{equation}
 i\,\partial_t\varrho_p=[\Omega_p+V_{\rm tot},\varrho_p]+i\,\mathcal C_p,\qquad
 i\,\partial_t\bar\varrho_p=[-\Omega_p+V_{\rm tot},\bar\varrho_p]+i\,\bar{\mathcal C}_p .
\label{S-eq:qke}
\end{equation}
The collision terms $\mathcal C_p$ and $\bar{\mathcal C}_p$ describe scattering, annihilation, and pair creation. The commutators describe oscillations due to mixing and coherent forward scattering (refraction). With our convention for $\bar\varrho_p$, $\Omega_p$ enters the two equations with opposite signs and $V_{\rm tot}$ with the same sign.

In $\Omega_p=M^2/(2p)+\Omega_p^{\rm th}$, the first term gives the relative phases that mass eigenstates accumulate in vacuum. In the flavor basis, $M^2=U\,{\rm diag}(0,\Delta m^2_{21},\Delta m^2_{31})\,U^\dagger$, where $U$ is the mixing matrix and $\Delta m^2_{ij}=m_i^2-m_j^2$. The third mass eigenstate is the heaviest for normal ordering and the lightest for inverted ordering. For each ordering, we use the mixing angles and mass splittings of Ref.~\cite{Esteban:2024eli} and set the CP phase $\delta=0$ unless stated otherwise.

Particles and antiparticles contribute to thermal refraction with the same sign, even in a charge-symmetric gas. For $\ell=e,\mu$, the enthalpy density $h_\ell=\rho_\ell+\mathcal P_\ell$ includes the energy density and pressure of $\ell^-$ and $\ell^+$ with their physical mass. With $G_F$ the Fermi constant and $m_W$ the $W$ mass, the thermal potential is~\cite{Notzold:1987ik,Langacker:1992xk,Froustey:2020mcq}
\begin{equation}
 \Omega_p^{\rm th}=-\frac{2\sqrt2\,G_Fp}{m_W^2}{\rm diag}(h_e,h_\mu,0).
\label{S-eq:enthalpy}
\end{equation}
For an ultrarelativistic species, $\mathcal P_\ell=\rho_\ell/3$ and $h_\ell=4\rho_\ell/3$.

In forward scattering, the outgoing particles have the same momenta as the incoming particles. Interference between the scattered and incident waves can shift the phase. The net densities of electrons and muons and neutrino self-refraction contribute to the momentum-independent potential $V_{\rm tot}$. Omitting a multiple of the identity, we obtain
\begin{equation}
 V_{\rm tot}=\sqrt2\,G_F\mathcal A+V,\qquad
 V=\sqrt2\,G_F\,{\rm diag}(\Delta n_e,\Delta n_\mu,0)+V_\tau+V_\mu .
\end{equation}
The leading term in $V_{\rm tot}$ commutes with $\mathcal A$ because it is proportional to this matrix. The charged leptons in the loop have different masses, so their contributions depend on flavor. Averaging the tau contribution to the forward scattering amplitude over the background neutrinos gives~\cite{Botella:1986wy,Mirizzi:2009td}
\begin{equation}
V_\tau=-\frac{G_F^2m_\tau^2}{\pi^2}\big[\{P_\tau,{\cal A}\}+({\rm tr}{\cal A}-{\cal A}_{\tau\tau})P_\tau\big],
\label{S-eq:tau}
\end{equation}
where $P_\tau$ projects onto the tau flavor and $m_\tau$ is the tau mass. In the notation of Ref.~\cite{Mirizzi:2009td}, Eq.~(3.8) uses $N_\nu=\mathcal A$ and $T=P_\tau$. The correction enters with a minus sign, $-\sqrt2\,G_F\epsilon=-G_F^2m_\tau^2/\pi^2$, where $\epsilon=G_Fm_\tau^2/(\sqrt2\,\pi^2)\simeq2.64\times10^{-6}$. The smaller term $V_\mu$ includes mixed muon and tau loops~\cite{Botella:1986wy}. We switch both loop terms on or off together.

The small electron excess that balances the proton charge dominates $\Delta n_e$ once muons disappear. For zero total lepton number, $\mathrm{tr}\,\mathcal A=-n_p$. Since $n_p/s\sim10^{-10}\ll L_{\rm amp}$, we neglect $n_p$ when computing the initial spectra and chemical potentials of charged leptons. We keep $\Delta n_e=n_p-\Delta n_\mu$ in $V$. We infer the equilibrium proton fraction in this potential from the mean electron neutrino asymmetry. For BBN, we evolve the neutron abundance independently.

In chemical equilibrium, muon decay and inverse decay imply $\mu_{\mu^-}-\mu_{e^-}=\mu_{\nu_\mu}-\mu_{\nu_e}$. The equilibrium density $\Delta n_\mu^{\rm eq}$ follows from this condition and charge neutrality. With $H=\dot a/a$ the Hubble rate, the approach to equilibrium obeys~\cite{Tran:2026pme,Froustey:2026khi}
\begin{equation}
(\partial_t+3H)\Delta n_\mu=-\Gamma_\mu(T)\,\big[\Delta n_\mu-\Delta n_\mu^{\rm eq}({\cal A},T)\big],
\label{S-eq:muons}
\end{equation}
where $\Gamma_\mu$ includes the decay rate corrected for time dilation and a small scattering contribution. A change in $a^3\Delta n_\mu$ adds the same change to $a^3\mathcal A_{ee}$ and its opposite to $a^3\mathcal A_{\mu\mu}$, conserving both family charges in this transfer.

\subsection{\texorpdfstring{Integrated evolution and rapid oscillations}{Integrated evolution and rapid oscillations}}
\label{S-sec:average}

At large asymmetries, tree-level self-refraction produces the fastest oscillations. To find its effect on $\mathcal A$, we subtract the antineutrino QKE from the neutrino QKE in Eq.~\eqref{S-eq:qke} and integrate over $d^3q=a^3d^3p$. With $\mathcal C=\int d\Gamma\,(\mathcal C_p-\bar{\mathcal C}_p)$, we obtain the integrated equation including refraction from net particle densities~\cite{Froustey:2021azz}
\begin{equation}
i(\partial_t+3H){\cal A}=\int\! d\Gamma\,\big[\Omega_p,\varrho_p+\bar\varrho_p\big]+\big[V,{\cal A}\big]+i\,{\cal C}.
\label{S-eq:A}
\end{equation}
The opposite signs of $\Omega_p$ give the sum of the two density matrices in the first commutator. The potential $V_{\rm tot}$ multiplies their difference, so its integrated contribution is $[V_{\rm tot},\mathcal A]$. The tree-level term cancels exactly since $[\mathcal A,\mathcal A]=0$.

The tree-level potential still rotates each momentum mode rapidly about $\mathcal A$. When this rotation dominates, we use adiabatic transfer of averaged oscillations (ATAO)~\cite{Froustey:2020mcq,Froustey:2021azz}. To leading order, averaging the rapid phases leaves both density matrices diagonal in the instantaneous eigenbasis $W$ of $\mathcal A$,
\begin{equation}
{\cal A}=W\,{\rm diag}(\lambda_1,\lambda_2,\lambda_3)\,W^\dagger,\qquad \varrho_p=W\,{\rm diag}(f_{p,1},f_{p,2},f_{p,3})\,W^\dagger,
\label{S-eq:basis}
\end{equation}
and likewise for $\bar\varrho_p$. We include the small tilt of the rotation axis due to $\Omega_p$ in the numerical evolution.

Averaging the rapid oscillations leaves six occupation numbers at each momentum. We start from Fermi-Dirac spectra and evolve these occupations with the full matrix collision integrals~\cite{Froustey:2021azz}. Energy exchange with the electromagnetic plasma can distort the distributions of $\nu_e$ and $\bar\nu_e$ that enter the neutron-proton conversion rates. We include the plasma QED corrections in $H$. For the analytical estimates of damping and resonant mixing, we use thermal spectra and small chemical potentials.

\subsection{\texorpdfstring{Erasure by collisions}{Erasure by collisions}}
\label{S-sec:loss}

To separate redistribution among flavors from erasure, consider $a^6{\rm tr}(\mathcal A^2)=a^6\sum_{\alpha,\beta}|\mathcal A_{\alpha\beta}|^2$. Each density matrix in Eq.~\eqref{S-eq:basis} commutes with $\mathcal A$. By cyclicity of the trace, the commutators in Eq.~\eqref{S-eq:A} conserve this quantity to leading order in ATAO.

Neutrino collisions conserve $\mathcal A$ if all flavors interact equally. Scattering on $e^\pm$ preserves its diagonal entries. Since $\nu_e$ scatter more strongly than $\nu_\mu$ and $\nu_\tau$, these collisions damp the coherences $\mathcal A_{e\mu}$ and $\mathcal A_{e\tau}$.

To isolate damping by collisions with electrons and positrons, we omit the diagonal transfer of lepton number from muon reactions in Eq.~\eqref{S-eq:muons} when deriving Eq.~\eqref{S-eq:trace}. The numerical evolution includes both processes.

For small asymmetries near thermal equilibrium, the momentum-averaged damping rate is $D\simeq1.3G_F^2T^5$~\cite{Dolgov:2002ab,Dolgov:2002wy}. The only nonzero entries of $\mathcal C$ in this approximation are $\mathcal C_{e\beta}=-D\mathcal A_{e\beta}$ and their conjugates for $\beta=\mu,\tau$. Multiplying Eq.~\eqref{S-eq:A} by $\mathcal A$ and taking the trace gives
\begin{equation}
(\partial_t+6H)\,{\rm tr}({\cal A}^2)=2\,{\rm tr}({\cal A}\,{\cal C})=-4D\left(|{\cal A}_{e\mu}|^2+|{\cal A}_{e\tau}|^2\right).
\label{S-eq:trace}
\end{equation}
For a diagonal $\mathcal A$ or a pure $\mu$-$\tau$ coherence, the right-hand side vanishes. Even at $T\gtrsim1.4\,\MeV$, where $D>H$, efficient erasure requires appreciable coherence between $\nu_e$ and another flavor.

For example, let the asymmetry be diagonal in the mass basis, $\mathcal A=\Delta n_\nu(\mathbf 1-3|\nu_j\rangle\langle\nu_j|)$, with net density $-2\Delta n_\nu$ in state $j$ and $\Delta n_\nu$ in each of the other two states. Substitution gives
\begin{equation}
(\partial_t+6H)\,{\rm tr}({\cal A}^2)=-6D\,|U_{ej}|^2\left(1-|U_{ej}|^2\right){\rm tr}({\cal A}^2) .
\label{S-eq:share}
\end{equation}
Since $|U_{e3}|^2\simeq0.02$, the loss is about ten times slower for $j=3$ than for $j=1,2$. This explains the persistent difference with $\nu_3$ once the other two asymmetries nearly equalize.

\subsection{\texorpdfstring{Numerical evolution of the neutrino spectra}{Numerical evolution of the neutrino spectra}}
\label{S-sec:integration}

To compute the helium abundance, we follow the electron neutrino and antineutrino spectra through neutron freeze-out. The total neutrino energy density after decoupling determines \neff.

At $T_{\rm cm}=0.5\,\MeV$, we project the density matrices onto the eigenstates of the vacuum and thermal Hamiltonian $\Omega_p$ and average the occupations over the preceding $\Delta\ln a=0.1$. For a spatially varying gas, we use the mean spectra. We continue the uniform evolution without self-refraction down to $T_{\rm cm}=0.01\,\MeV$.

\begin{table}[t!]

\begin{ruledtabular}
\begin{tabular}{lccc}
 & Uniform ATAO & Full QKEs in a uniform gas & Spatial ATAO\\\hline
Application & Fig.~\ref{fig:example} and first two panels of Fig.~\ref{fig:helium} & Sec.~\ref{S-sec:fullcompare} & Right panel of Fig.~\ref{fig:helium}\\
$T_{\rm cm}$ interval in MeV & $20$ to $0.5$ & $5.5$ to $0.8$ & $5.2$ to $0.5$\\
Method & DOP853 and RKC & Backward differentiation & DOP853 and RKC\\
Tolerance & $10^{-9}$ or $10^{-7}$ for rotations & $10^{-6}$ relative & $10^{-7}$ for rotations\\
$\Delta\ln a$ above $2\,\MeV$ & $2.5\times10^{-4}$ & Adaptive & $2.5\times10^{-4}$\\
$\Delta\ln a$ below $2\,\MeV$ & $10^{-3}$ & Adaptive & $5\times10^{-4}$ after growth\\
Spatial domain & Uniform & Uniform & Periodic cube, $16^3$ sites (Sec.~\ref{S-sec:spatialmodel})
\end{tabular}
\end{ruledtabular}
\caption{Numerical evolution for Fig.~\ref{fig:example} and Fig.~\ref{fig:helium} of the main text and the comparison in Sec.~\ref{S-sec:fullcompare}. We start at $T_{\rm cm}=20\,\MeV$ and use composite Simpson quadrature on 31 equally spaced points in $0.02\le p/T_{\rm cm}\le23$. We use uniform ATAO before the spatial evolution and outside the interval for the full QKEs until $T_{\rm cm}=0.5\,\MeV$. The values of $\Delta\ln a$ give the steps for collision updates during flavor conversion.}
\label{S-tab:setup}
\end{table}

All three calculations in Table~\ref{S-tab:setup} begin with implicit Radau integration at relative tolerance $10^{-6}$. We use absolute tolerances of $10^{-12}$ for the occupations and $10^{-10}$ for $T/T_{\rm cm}$. For the comoving asymmetry matrix $B=a^3\mathcal A$, the tolerance is $10^{-8}$ times the largest initial $|B_{\alpha\alpha}|$. For the full QKEs, we set the absolute tolerance on the density matrix entries to $10^{-9}$. In the uniform comparison of Sec.~\ref{S-sec:fullcompare}, we compute $\Delta n_\mu^{\rm eq}$ in Eq.~\eqref{S-eq:muons} by direct quadrature in ATAO and by an eight-term fugacity expansion in the full QKEs.

During conversion in ATAO, we integrate flavor rotations with the eighth-order Dormand-Prince method (DOP853) and collisions with a stabilized Runge-Kutta-Chebyshev method (RKC). For Fig.~\ref{fig:example} of the main text, two half rotations bracket each collision update, with a tolerance of $10^{-9}$ for the rotations. For the uniform gas in Fig.~\ref{fig:helium}, we also integrate the collision term at pairs of Gauss-Legendre nodes during precession. This quadrature applies throughout the spatial panel. We aim for a phase advance of $0.7$ radians per subdivision and allow up to 256 subdivisions per step.

While the gas is nearly uniform, we adjust the steps for uniform ATAO in Table~\ref{S-tab:setup} to avoid sampling the same precession phases repeatedly. Once large spatial variations develop, we draw each step uniformly between $60\%$ and $100\%$ of the value in the last column.

\section{\texorpdfstring{Phase shifts from neutrino masses and refraction}{Phase shifts from neutrino masses and refraction}}
\label{S-sec:effects}

Even frequent collisions erase the asymmetries slowly if the electron flavor has little coherence with either of the other flavors [Eq.~\eqref{S-eq:trace}]. The off-diagonal entries of the neutrino mass-squared matrix generate $\mathcal A_{e\mu}$ and $\mathcal A_{e\tau}$.

The energy splitting between two states sets the rate at which their relative phase changes. If this rotation is rapid, successive contributions to the coherence tend to cancel. To find when they can reinforce each other, we calculate how neutrino masses and refraction split the energies as the plasma cools. In Fig.~\ref{fig:rates} of the main text, we compare each contribution with the damping rate $D$.

\subsection{\texorpdfstring{Phase frequencies in a thermal gas}{Phase frequencies in a thermal gas}}
\label{S-sec:rates}

For each effect, we compare two states $i,j$ whose energies it splits. Using the same net density for each comparison lets us determine the relative importance of the different interactions at a given temperature. A resonance requires cancellation of signed frequencies for the same pair of states.

Consider a thermal gas with net neutrino densities $(\Delta n_\nu,0,-\Delta n_\nu)$ in an ordered basis $(i,j,k)$. We use $f_p(\xi)=[\exp(p/T-\xi)+1]^{-1}$ with $\Delta n_\nu=T^3(\xi+\xi^3/\pi^2)/6$. An infinitesimal rotation in the $ij$ plane creates a coherence without changing the populations to first order. The same angle rotates both spectra and $\mathcal A$. Eliminating this angle gives
\begin{equation}
\varrho_{p,ij}=\frac{f_p(\xi)-f_p(0)}{\Delta n_\nu}\,{\cal A}_{ij},\qquad
\bar\varrho_{p,ij}=\frac{f_p(-\xi)-f_p(0)}{\Delta n_\nu}\,{\cal A}_{ij}.
\end{equation}

For a contribution diagonal in this basis, let $\omega_p=(\Omega_p)_{ii}-(\Omega_p)_{jj}$. For an interaction in $V$, let $v$ be the coefficient of $\mathcal A_{ij}$ in the linearized commutator $[V,\mathcal A]_{ij}$. The signed coefficient in $i(\partial_t+3H)\mathcal A_{ij}=r_{ij}\mathcal A_{ij}$ is
\begin{equation}
 r_{ij}=v+\frac{1}{\Delta n_\nu}\int d\Gamma\,\omega_p\,g_p,\qquad
 g_p=f_p(\xi)+f_p(-\xi)-2f_p(0).
\label{S-eq:rate}
\end{equation}
The phase frequency in Fig.~\ref{fig:rates} of the main text is $R=|r_{ij}|$ for each term taken separately. The limit at $\Delta n_\nu=0$ follows by continuity.

The terms linear in $\xi$ cancel in $g_p$. The vacuum and thermal terms in Eq.~\eqref{S-eq:rate} weight the remaining excess by $1/p$ and $p$, respectively. In the mass basis, $\omega_p=\Delta m^2_{ij}/(2p)$. In the flavor basis, the thermal splitting for $(i,j)=(e,\tau)$ is $\omega_p=-2\sqrt2G_Fp\,h_e/m_W^2$ from Eq.~\eqref{S-eq:enthalpy}. For relativistic neutrinos, the corresponding moments are
\begin{equation}
 \int d\Gamma\,\frac{g_p}{p}=\frac{\xi^2 T^2}{4\pi^2},\qquad
 \int d\Gamma\,p\,g_p=\frac{\xi^2 T^4}{4}\left(1+\frac{\xi^2}{2\pi^2}\right).
\end{equation}
For both thermal refraction and the tau loop, we evaluate the $e$-$\tau$ splitting at net neutrino densities $(\Delta n_\nu,-\Delta n_\nu,0)$ in flavor order $(e,\mu,\tau)$. With $\mathrm{tr}\,\mathcal A=0$, Eq.~\eqref{S-eq:tau} gives $[V_\tau,\mathcal A]_{e\tau}=G_F^2m_\tau^2\mathcal A_{ee}\mathcal A_{e\tau}/\pi^2$ to linear order in the coherence. For small $|\xi|$, the three magnitudes are
\begin{equation}
R_{\rm mix}^{ij}=\frac{9\,|\Delta m^2_{ij}|}{2\pi^2 T^4}\,|\Delta n_\nu|,\qquad
R_{\rm th}=\frac{18\sqrt2\,G_F h_e}{m_W^2 T^2}\,|\Delta n_\nu|,\qquad
R_\tau=\frac{G_F^2m_\tau^2}{\pi^2}\,|\Delta n_\nu| .
\label{S-eq:three}
\end{equation}
At fixed $\Delta n_\nu$ and $T$, the full thermal moments multiply the first and second estimates by $(1+u)^{-2}$ and $(1+u/2)/(1+u)^2$, respectively, with $u=\xi^2/\pi^2$. The loop frequency is linear in the net density at any $\xi$.

For refraction on net electron and muon densities, we use the $\mu$-$\tau$ splitting at $(\mathcal A_{ee},\mathcal A_{\mu\mu},\mathcal A_{\tau\tau})=(0,\Delta n_\nu,-\Delta n_\nu)$. In chemical equilibrium, nonrelativistic muons have $\Delta n_\mu\simeq4(m_\mu T/2\pi)^{3/2}e^{-m_\mu/T}\sinh(\mu_{\mu^-}/T)$. Neglecting the proton density and using $|\mu_{e^-}|\ll|\mu_{\nu_\mu}|\ll T$ gives
\begin{equation}
R_\ell=\sqrt2\,G_F|\Delta n_\mu|\simeq24\sqrt2\,G_F\left(\frac{m_\mu}{2\pi T}\right)^{3/2}e^{-m_\mu/T}\,|\Delta n_\nu| .
\label{S-eq:real}
\end{equation}
In the same approximation, $\Delta n_e=-\Delta n_\mu$, so the $e$-$\mu$ splitting is twice as large. We use this equilibrium estimate to compare phase frequencies. In the evolution, $\Delta n_\mu$ obeys Eq.~\eqref{S-eq:muons}.

For Fig.~\ref{fig:rates} of the main text, we evaluate the thermal moments and the equilibrium muon density at photon temperature $T$, including the variation of $T/T_{\rm cm}$. We set $|\Delta n_\nu|/s=0.01$. For the vacuum contribution, the net densities of mass eigenstates $i$ and $j$ are $\Delta n_\nu$ and zero, respectively. To leading order, the common density factor cancels in $R_\tau/R_{\rm mix}^{31}$. The two magnitudes are equal at
\begin{equation}
T=\left(\frac{9\,|\Delta m^2_{31}|}{2\,G_F^2\,m_\tau^2}\right)^{1/4}\simeq2.3\,\MeV .
\label{S-eq:Tcross}
\end{equation}

\subsection{\texorpdfstring{Subleading contributions}{Subleading contributions}}
\label{S-sec:ranking}

When two large phase shifts nearly cancel, a small correction can change the resonance temperature. Table~\ref{S-tab:effects} compares the contributions at $5\,\MeV$ for $|\Delta n_\nu|/s=0.004$. At fixed temperature, the leading frequencies in Eqs.~\eqref{S-eq:three} and~\eqref{S-eq:real} are proportional to $|\Delta n_\nu|$, so their ratios are independent of this choice. The potential from the electrons that balance the protons scales with $n_p$ and becomes relatively more important as the neutrino asymmetries decrease.

\begin{table}[t!]

\begin{ruledtabular}
\begin{tabular}{lcc}
Effect & $R/R_\tau$ at $5\,\MeV$ & Included in $\Omega_p$ or $V_{\rm tot}$\\\hline
\multicolumn{3}{l}{\emph{Neutrino masses}}\\
Atmospheric mass splitting & 0.04 & yes\\
Solar mass splitting & 0.001 & yes\\
Coherence between neutrinos and antineutrinos & $<10^{-8}$ & no\\\hline
\multicolumn{3}{l}{\emph{Electrons and muons in the plasma}}\\
Refraction on their asymmetries & 0.04 & yes\\
Electrons that balance the charge of protons & 0.005 & yes\\
Thermal refraction & 0.04 & yes\\
Thermal refraction at second order in $G_F$ & 0.004 & in Sec.~\ref{S-sec:comparison}\\
Charged pions & $4\times10^{-5}$ & no\\\hline
\multicolumn{3}{l}{\emph{Charged leptons in loops}}\\
Tau contribution to neutrino self-refraction & 1 & yes\\
Muon contribution to neutrino self-refraction & 0.01 & yes\\
Electroweak corrections to the loop coefficient & 0.03 & in Sec.~\ref{S-sec:comparison}\\
Tau contribution to refraction on charged particles & $10^{-7}$ & no\\
Virtual beta processes on nucleons & $10^{-11}$ & no\\
Photon exchange & 0 & no\\
\end{tabular}
\end{ruledtabular}
\caption{Phase frequencies at $T=5\,\MeV$ relative to $R_\tau$ of Eq.~\eqref{S-eq:three} for $|\Delta n_\nu|/s=0.004$. The last column identifies the contributions to the evolution equations.}
\label{S-tab:effects}
\end{table}

The gray band in Fig.~\ref{fig:rates} of the main text extends up to the largest estimated correction at each temperature. Between 1 and $10\,\MeV$, this correction amounts to at most $3.4\%$ of the largest phase frequency.

The contribution from the neutrino charge radius is proportional to the total electric charge, which vanishes~\cite{Horvat:1993au}. The tau loop correction to refraction on electrons and muons has the same coefficient for both~\cite{Botella:1986wy}. Only the small sum $\Delta n_e+\Delta n_\mu=n_p$ enters this correction.

At $5\,\MeV$, the largest corrections come from the electroweak shift of the loop coefficient and second-order thermal refraction on $e^\pm$. We estimate their magnitudes as $0.034R_\tau$ and $0.09R_{\rm th}$, respectively.

For the correction including neutrino targets, we use three times the second-order $\mu$-$\tau$ splitting~\cite{Langacker:1992xk,Fiorillo:2026ext}. For charged pions, we use $R_\ell\chi_\pi/\chi_\mu$, where $\chi_j$ is the derivative of the net density of species $j$ with respect to its chemical potential at zero chemical potential in an ideal gas.

\section{Flavor resonances and loss of the asymmetry}
\label{S-sec:crossings}

From Eq.~\eqref{S-eq:three}, we can estimate when neutrino masses and refraction produce comparable phase shifts. To determine whether they cancel, we need their signs for the same pair of flavors. When the sum vanishes, the contributions to the coherence add in phase. The longer the gas stays near this resonance, the more time collisions have to erase the asymmetries [Eq.~\eqref{S-eq:trace}].

At fixed flavor ratios, the vacuum contribution grows relative to the tau loop as $T^{-4}$. A cancellation at one temperature would soon end as the plasma cooled. In the example of Fig.~\ref{fig:example} of the main text, however, conversion of $\nu_\tau$ into $\nu_e$ changes the net electron neutrino density. For normal ordering, the resulting shift in the tau loop potential can offset the effect of cooling and prolong the resonance.

\subsection{\texorpdfstring{Signed contributions to the phase}{Signed contributions to the phase}}
\label{S-sec:signed}

The mass ordering determines whether vacuum mixing can offset the phase shift from the tau loop. To compare the two terms, consider thermal spectra in the instantaneous eigenbasis of $\mathcal A$. The sum of the neutrino and antineutrino occupations is even in the chemical potential. The first correction is quadratic in $\xi$, while the corresponding eigenvalue of $\mathcal A$ is linear in $\xi$ at small asymmetries. Rotating back to the flavor basis gives, up to a multiple of the identity,
\begin{equation}
 \int d\Gamma\,\frac{\varrho_p+\bar\varrho_p}{2p}=\kappa\mathcal A^2,\qquad
 \kappa=\frac{9}{2\pi^2T^4}.
 \label{S-eq:massmoment}
\end{equation}

The mass contribution to Eq.~\eqref{S-eq:A} is $\kappa[M^2,\mathcal A^2]=\kappa[\{M^2,\mathcal A\},\mathcal A]$. Like the term $[V_\tau,\mathcal A]$, this commutator rotates the eigenstates of $\mathcal A$ while preserving its comoving eigenvalues. Collisions reduce their squared sum [Eq.~\eqref{S-eq:trace}].

For a diagonal initial state, the off-diagonal mass term generates coherence between $\nu_\tau$ and $\nu_e$ through the source
{
\begin{equation}
 S_{\tau e}=\left.\kappa[M^2,\mathcal A^2]_{\tau e}\right|_{\rm diag}
 =\kappa(M^2)_{\tau e}\big(\mathcal A_{ee}^2-\mathcal A_{\tau\tau}^2\big).
\label{S-eq:source}
\end{equation}
}
At this order, equal and opposite electron and tau neutrino asymmetries give a vanishing source. For the initial composition of Fig.~\ref{fig:example} of the main text, $|\mathcal A_{ee}|\ll|\mathcal A_{\tau\tau}|$. The mass term can already generate coherence while the loop contribution to its phase is negligible.

To locate resonances near a state diagonal in the flavor basis, we separate the signed coefficient of each coherence from the terms that generate it. For flavors $\alpha,\beta$, the momentum-integrated contribution of the diagonal entries of $\Omega_p$ per unit net density is
\begin{equation}
 w_{\alpha\beta}=\kappa\big[(M^2)_{\alpha\alpha}-(M^2)_{\beta\beta}\big]
 -\frac{18\sqrt2\,G_F}{m_W^2T^2}(h_\alpha-h_\beta),\qquad h_\tau=0 .
\end{equation}
For the remaining flavor $\gamma$, the condition $\mathrm{tr}\,\mathcal A=0$ gives $(\mathcal A^2)_{\alpha\beta}=-\mathcal A_{\gamma\gamma}\mathcal A_{\alpha\beta}$ to linear order in the coherences. Let $r_{\alpha\beta}$ denote the coefficient of $\mathcal A_{\alpha\beta}$ in $i(\partial_t+3H)\mathcal A_{\alpha\beta}$ due to mixing and refraction. Neglecting the proton contribution and the muon loop, we find
\begin{align}
r_{\mu e}&=2\sqrt2\,G_F\,\Delta n_\mu-w_{\mu e}\,{\cal A}_{\tau\tau},\nonumber\\
r_{\tau e}&=\sqrt2\,G_F\Delta n_\mu-\frac{G_F^2m_\tau^2}{\pi^2}{\cal A}_{ee}-w_{\tau e}\,{\cal A}_{\mu\mu},\label{S-eq:pairs}\\
r_{\tau\mu}&=-\sqrt2\,G_F\Delta n_\mu-\frac{G_F^2m_\tau^2}{\pi^2}{\cal A}_{\mu\mu}-w_{\tau\mu}\,{\cal A}_{ee}.\nonumber
\end{align}
In chemical equilibrium, $\Delta n_\mu$ is proportional to $\mathcal A_{\mu\mu}-\mathcal A_{ee}$ at small asymmetries. At this order, a common rescaling of the charges leaves the resonance condition $r_{\alpha\beta}=0$ unchanged.

\subsection{\texorpdfstring{How conversion prolongs a resonance}{How conversion prolongs a resonance}}
\label{S-sec:feedback}

Consider the initial charges of Fig.~\ref{fig:example} of the main text. At $L_e=0$, the net density of electron neutrinos compensates the excess of electrons, so $\mathcal A_{ee}=-\Delta n_e=\Delta n_\mu-n_p$. The tau loop and the net charged leptons contribute $r_\tau$ and $r_\ell$, respectively, to $r_{\tau e}$. Neglecting $n_p$ before flavor conversion, we find from Eq.~\eqref{S-eq:pairs} that

\begin{equation}
 \frac{r_\tau}{r_\ell}=-\frac{G_F m_\tau^2}{\sqrt{2}\,\pi^2}\simeq-2.6\times10^{-6}.
\label{S-eq:initialratio}
\end{equation}

Since $|\Delta n_\mu|\ll sL_\tau$ near the onset of conversion, we take $\mathcal A_{ee}=0$ and $\mathcal A_{\tau\tau}=-\mathcal A_{\mu\mu}=b>0$ to leading order. We keep the potential $\sqrt2G_F\Delta n_\mu<0$, which lowers the tau level relative to the electron level. To follow the tau state as the muons disappear, we neglect damping and mixing with $\nu_\mu$.

In the $e$-$\tau$ subspace, the eigenvalues of $\mathcal A$ are $0$ and $b$. In the adiabatic limit, the state with eigenvalue $b$ follows the lower branch from $\nu_\tau$ toward a mixture of $\nu_\tau$ and $\nu_e$. Its electron fraction $x=\mathcal A_{ee}/b$ fixes the coherence $|\mathcal A_{\tau e}|=b\sqrt{x(1-x)}$. Since $\mathcal A^2=b\mathcal A$ in this subspace, the equation for the coherence after muon disappearance reduces to
\begin{equation}
 i(\partial_t+3H)\mathcal A_{\tau e}
 =r_{\tau e}\mathcal A_{\tau e}+\kappa(M^2)_{\tau e}b^2(2x-1),\qquad
 r_{\tau e}=b\left(w_{\tau e}-\frac{G_F^2m_\tau^2}{\pi^2}\,x\right).
\label{S-eq:feedback}
\end{equation}
The off-diagonal mass term creates coherence even at $x=0$. For normal ordering, the positive mass contribution to $w_{\tau e}$ grows as $T^{-4}$ while the thermal contribution falls approximately as $T^2$. Conversion raises $x$, allowing the loop term to offset the growing mass contribution. For inverted ordering, the mass and loop terms have the same sign for $x>0$.

The width of the resonance follows from the dependence of $x$ on $w_{\tau e}$. The effective Hamiltonian has diagonal splitting $r_{\tau e}$ and off-diagonal magnitude $bh$, with $h=\kappa|(M^2)_{\tau e}|$. Diagonalizing it on the lower branch gives
\begin{equation}
 w_{\tau e}=\frac{G_F^2m_\tau^2}{\pi^2}\,x+h\,\frac{2x-1}{\sqrt{x(1-x)}} .
\end{equation}
At maximal coherence, $x=1/2$, the slope at fixed $h$ increases from $4h$ to $4h+G_F^2m_\tau^2/\pi^2$. The loop widens the range of $w_{\tau e}$ over which the two flavors remain coherent. During cooling, $h$ also grows as $T^{-4}$. The duration of erasure depends on how $w_{\tau e}(T)$ and $h(T)$ traverse this interval while $D$ is large.

\subsection{\texorpdfstring{Role of the muon flavor in erasure}{Role of the muon flavor in erasure}}
\label{S-sec:three}

If the muon asymmetry remained fixed, even complete equilibration of the electron and tau flavors would leave much of the initial imbalance intact. To see how the resonance also involves $\nu_\mu$, we restore its mixing with the other flavors. Evaluating the mass term of Sec.~\ref{S-sec:signed} on the undamped two-state solution gives
\begin{equation}
\kappa[M^2,\mathcal A^2]_{e\mu}
 =\kappa b^2(1-x)(M^2)_{e\mu}
 -\kappa b\,\mathcal A_{e\tau}(M^2)_{\tau\mu}.
\label{S-eq:musource}
\end{equation}
The first term generates $\mathcal A_{e\mu}$ even at $x=0$. The second term couples $\mathcal A_{e\mu}$ to the growing $\mathcal A_{e\tau}$ through mixing between $\nu_\tau$ and $\nu_\mu$.

Once all three flavors mix, the electron asymmetry can vanish even for large coherences. Let the comoving matrix $B$ have eigenvalues $b_j$ and eigenstates $|j\rangle$, with electron fractions $p_j=|\langle\nu_e|j\rangle|^2$. The comoving electron neutrino asymmetry is the weighted mean $B_{ee}=\sum_j p_j b_j$. The two coherences in the loss rate of Eq.~\eqref{S-eq:trace} measure the variance,
\begin{equation}
|B_{e\mu}|^2+|B_{e\tau}|^2
  =(B^2)_{ee}-B_{ee}^2
  =\sum_j p_j(b_j-B_{ee})^2.
\label{S-eq:variance}
\end{equation}
Opposite asymmetries can cancel in the mean and still give a large variance.

The amount of erasure gives a direct test of the role of $\nu_\mu$. For the initial state of Fig.~\ref{fig:example}, write $B_{\rm i}={\rm diag}(0,-b_0,b_0)$ with $b_0>0$. If $B_{\mu\mu}$ stayed fixed, conservation of ${\rm tr}\,B$ would imply $B_{ee}+B_{\tau\tau}=b_0$. Even with damping,
\begin{equation}
{\rm tr}(B^2)\ge b_0^2+B_{ee}^2+B_{\tau\tau}^2
 \ge \tfrac32 b_0^2=\tfrac34\,{\rm tr}(B_{\rm i}^2).
\label{S-eq:mufixed}
\end{equation}
Both uniform solutions in Fig.~\ref{fig:example} of the main text fall below this bound, so muon flavor participates in erasure. At $T=4\,\MeV$, less than a tenth of the initial squared magnitude remains with the loop correction, compared with over half without it.

\subsection{\texorpdfstring{Surviving flavor asymmetries}{Surviving flavor asymmetries}}
\label{S-sec:survival}

Equation~\eqref{S-eq:trace} describes the decay of the squared magnitude of the asymmetry, including its coherences. To quantify the differences between flavor populations after decoupling, we average the charges in Eq.~\eqref{S-eq:L} over rapid oscillations and, for spatial solutions, over the volume. The surviving fraction $f$ measures the spread of these three diagonal entries relative to the initial spread in family charges,
\begin{equation}
 f=\left[\frac{\sum_\alpha (L_{\nu_\alpha}^{\rm fin}-\overline L_\nu^{\rm fin})^2}{\sum_\alpha (L_\alpha-\overline L)^2}\right]^{1/2},\qquad
 \overline L_\nu^{\rm fin}=\frac13\sum_\alpha L_{\nu_\alpha}^{\rm fin},\qquad
 \overline L=\frac13\sum_\alpha L_\alpha .
\label{S-eq:survival}
\end{equation}

For normal ordering, the loop reduces the median surviving fraction nearly fivefold in a uniform gas (Table~\ref{S-tab:left}). For inverted ordering, the change is small.

\begin{table}[t!]

\begin{ruledtabular}
\begin{tabular}{lcc}
 & Normal ordering & Inverted ordering\\\hline
Thermal refraction and net electron and muon densities & $17.0\%$ & $9.1\%$\\
Including the loop correction & $3.6\%$ & $9.7\%$\\
\end{tabular}
\end{ruledtabular}
\caption{Median fraction of the initial spread in flavor charges that survives at $T_{\rm cm}=0.01\,\MeV$ in a uniform gas [Eq.~\eqref{S-eq:survival}]. Within each mass ordering, both rows use the same initial compositions with $0.008\leq L_{\rm amp}<0.034$.}
\label{S-tab:left}
\end{table}

\section{\texorpdfstring{Spatial variations in the neutrino flavor composition}{Spatial variations in the neutrino flavor composition}}
\label{S-sec:space}

The uniform solution of Sec.~\ref{S-sec:feedback} stays near resonance because the phase frequency in Eq.~\eqref{S-eq:feedback} depends on the electron neutrino asymmetry. Consider two points in the plasma at the same temperature but with slightly different net densities of $\nu_e$. If flavor conversion begins earlier at one point, the two densities can diverge further~\cite{Raffelt:2013rqa,Mangano:2014zda,Duan:2014gfa}.

As neutrinos travel through the plasma, they couple the evolution at different positions. We derive how this motion selects the wavelengths that grow. If the local asymmetries develop opposite signs, they can cancel in the spatial mean even when their magnitudes remain large. We follow the gas in three dimensions to separate this cancellation from erasure by collisions.

\subsection{\texorpdfstring{Neutrino streaming and flavor currents}{Neutrino streaming and flavor currents}}
\label{S-sec:streaming}

Neutrinos arriving from different regions can have different flavor compositions. For neutrino velocity $\mathbf v$, the resulting flavor current is $\mathbf J=\int d\Gamma\,\mathbf v\,(\varrho_p-\bar\varrho_p)$. We take time derivatives at fixed comoving position and momentum and use the physical gradient $\nabla$. Streaming and tree-level self-refraction alone give
\begin{equation}
(\partial_t+{\bf v}\cdot\nabla)\varrho_p=-i\sqrt2\,G_F\big[{\cal A}-{\bf v}\cdot{\bf J},\varrho_p\big],\qquad (\partial_t+3H){\cal A}=-\nabla\cdot{\bf J}.
\label{S-eq:stream}
\end{equation}
Tree-level refraction cancels in the integrated difference of the two QKEs, leaving the divergence of the current.

The flavor current is the dipole moment of the angular distribution. For a perturbation with physical wave number $k\ll\sqrt2\,G_F|\lambda_i-\lambda_j|$, neutrinos precess many times while crossing a wavelength. The current follows the slowly varying gradient of $\mathcal A$.

Between collisions, neutrinos cross many wavelengths of a growing perturbation. We take the occupation numbers in the local eigenbasis of $\mathcal A$ at each momentum to be common to the volume. By Eqs.~\eqref{S-eq:Adef} and~\eqref{S-eq:basis}, the integrated eigenvalues $\lambda_i$ are spatially uniform, while the flavor content of each eigenstate can vary with position.

To first order in gradients, the net density per unit solid angle is $({\cal A}+3{\bf v}\cdot{\bf J})/(4\pi)$. The factor of three follows from the angular average $\langle v_a v_b\rangle_\Omega=\delta_{ab}/3$. The potential and the angular distribution both contribute to the dipole in Eq.~\eqref{S-eq:stream}. With the common factor $1/(4\pi)$ removed, these terms give $[\mathcal A,3{\bf v}\cdot{\bf J}]-[{\bf v}\cdot{\bf J},\mathcal A]=4{\bf v}\cdot[\mathcal A,{\bf J}]$. Neglecting the slow time derivative of the current gives $\nabla{\cal A}=-4i\sqrt2\,G_F[{\cal A},{\bf J}]$. We invert this relation between distinct eigenstates of $\mathcal A$. With $P_i$ the projector onto eigenstate $i$, the current due to variations of the flavor basis is
\begin{equation}
{\bf J}=\frac{i}{8\sqrt2\,G_F}\sum_i\big[P_i,\nabla P_i\big],\qquad
\partial_t{\cal A}\big|_{\rm stream}=-\frac{i}{8\sqrt2\,G_F}\sum_i\big[P_i,\nabla^2P_i\big].
\label{S-eq:space}
\end{equation}
The streaming contribution to $\partial_t\mathcal A$ integrates to zero in a periodic volume. The mean can nevertheless evolve differently from a uniform solution because refraction depends on local flavor composition.

\subsection{\texorpdfstring{Growth of spatial variations}{Growth of spatial variations}}
\label{S-sec:waves}

Streaming changes the oscillation frequency by an amount proportional to $k^2$, whereas the phase shift from the loop correction depends on the local tau asymmetry. To find which wavelengths grow, we linearize about a stationary background and neglect expansion and collisions over a growth time.

Consider an isolated pair with $\lambda_j>\lambda_i$. Let $u_{\bf k}$ be the Fourier amplitude of $(W^\dagger\delta{\cal A}W)_{ij}$ in the background eigenbasis. A perturbation of the diagonal tau density in Eq.~\eqref{S-eq:tau} couples waves with opposite wave vectors. Choosing the phases so that $W_{\tau i}$ and $W_{\tau j}$ are real, we obtain
\begin{equation}
 i\dot u_{\bf k}=E_k u_{\bf k}+g(u_{\bf k}+u_{-{\bf k}}^*),\qquad
 E_k=E_{ij}+\frac{k^2}{4\sqrt2\,G_F(\lambda_j-\lambda_i)},\qquad
 g=\frac{G_F^2m_\tau^2}{\pi^2}(\lambda_j-\lambda_i)|W_{\tau i}W_{\tau j}|^2.
\label{S-eq:growth}
\end{equation}
Here, $E_{ij}$ is the uniform phase frequency at fixed $\mathcal A_{\tau\tau}$ in $V_\tau$, and $g$ accounts for its variation. For $u_{\bf k},u^*_{-{\bf k}}\propto\exp(\gamma_k t)$, we find $\gamma_k^2=-E_k(E_k+2g)$. Modes grow for $-2g<E_k<0$, with maximum rate $g$ if $E_k=-g$ lies within the range of the gradient expansion.

\begin{figure}[t!]
\centering
\includegraphics{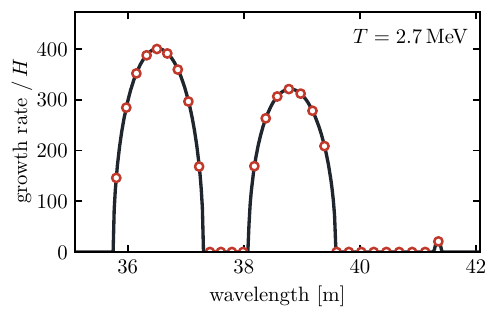}
\caption{Fastest growth rate at each wavelength about a stationary background at photon temperature $T=2.7\,\MeV$ for normal ordering and initial $L_e=-L_\mu\simeq0.0065$, $L_\tau=0$. The curve gives the gradient expansion. Circles give the growth rates from the collisionless QKEs resolved in momentum and direction.}
\label{S-fig:growth}
\end{figure}

Both eigenstates must contain tau flavor for this instability to develop. The large tau mass can make growth rapid compared with the damping of coherences involving $\nu_e$,
\begin{equation}
\frac{g}{D}\simeq\frac{1}{1.3\,\pi^2}\left(\frac{m_\tau}{T}\right)^2
\frac{\lambda_j-\lambda_i}{T^3}\,|W_{\tau i}|^2|W_{\tau j}|^2 .
\label{S-eq:gdamp}
\end{equation}
The damping of a wave depends on its flavor content. At tree level, scattering on $e^\pm$ preserves the integrated $\mu\tau$ coherence~\cite{Froustey:2021azz}. A pure $\mu\tau$ coherence does not enter the loss rate in Eq.~\eqref{S-eq:trace} directly. The mass term in Eq.~\eqref{S-eq:A} can couple it to coherences involving $\nu_e$. Collisions damp these coherences and reduce the local asymmetry.

A single pair in Eq.~\eqref{S-eq:growth} gives one connected interval of unstable wave numbers. For three flavors, a change in the local tau density couples all three coherences. We linearize the evolution equations for their real and imaginary parts. The largest real part of the six eigenvalues gives the growth rate at each wavelength. It has two prominent peaks in Fig.~\ref{S-fig:growth}.

The mode at the shorter peak wavelength grows without oscillating. At the longer wavelength, two coherences contribute with comparable amplitudes and the mode oscillates as it grows. Decoupling the flavor pairs eliminates this second peak.

To test the gradient expansion, we solve the linearized collisionless QKEs for each momentum and direction on the same stationary background at $T=2.7\,\MeV$. Of the 60 Gauss-Laguerre nodes in momentum, we use the 32 with $p/T_{\rm cm}<45$. We integrate over the cosine of the angle between the momentum and the wave vector with 16 Gauss-Legendre nodes. We follow the growing mode of the three-flavor gradient expansion at each wavelength.

Both prominent peaks in Fig.~\ref{S-fig:growth} also appear in the collisionless QKEs. The maximum growth rate of about $400H$ exceeds even the scattering rate of an electron neutrino of thermal energy~\cite{Ovchynnikov:2026vlq}. The fastest mode lies almost entirely in the $\mu,\tau$ sector, so damping the coherences involving $\nu_e$ changes its growth rate by less than $1\%$.

\subsection{\texorpdfstring{Local flavor evolution and common occupation numbers}{Local flavor evolution and common occupation numbers}}
\label{S-sec:spatialmodel}

Linear theory predicts the initial growth of small perturbations. Once these perturbations appreciably change refraction, we follow the nonlinear evolution in three dimensions with collisions and average over the rapid oscillations as in Sec.~\ref{S-sec:average}.

The probability $|W_{\alpha i}(\mathbf x,t)|^2$ that eigenstate $i$ has flavor $\alpha$ varies with position. We evolve $W$ at each lattice site using Eqs.~\eqref{S-eq:A} and~\eqref{S-eq:space} and average the collision integrals and densities of charged leptons over the volume.

\textit{Spatial perturbations.} At $T_{\rm cm}=5.2\,\MeV$, we perturb the local flavor basis by independent Gaussian rotations in a periodic cube (Table~\ref{S-tab:setup}). We use a root-mean-square amplitude of $10^{-21}$ for the off-diagonal entries.

For a larger initial rotation amplitude of $10^{-17}$, we find a peak spatial variation of $70\%$ in $\mathcal A$ [Eq.~\eqref{S-eq:spread}].

We set the initial side of the cube according to the flavor charges $X_\alpha=(n_\alpha-n_{\bar\alpha})_{\rm i}/T_{\rm cm,i}^3$. At $T_{\rm cm}=5\,\MeV$, let $H_5$ denote the expansion rate for $T=T_{\rm cm}$ and three thermal neutrino species with zero chemical potentials. For a side $b_{\rm box}$ times the reference length, the physical wave number of the fundamental mode at this temperature is
{
\begin{equation}
 \frac{k_{\min}}{H_5}\simeq\frac{4.36\times10^7}{b_{\rm box}}\left(\sum_\alpha X_\alpha^2\right)^{1/2}.
 \label{S-eq:box}
\end{equation}
}
We use $b_{\rm box}=1$ for the reference cube and $2$, $2.5$, $5$, $25$, or $50$ to include longer wavelengths.

As the characteristic wavelength grows, we double the comoving side at fixed site count. We add weak random perturbations at the longer wavelengths that now fit inside the volume. We damp the shortest waves while preserving the spatial mean and the local eigenvalues of $\mathcal A$ to numerical accuracy.

\textit{Nearly degenerate eigenvalues.} Both the averaging of rapid oscillations and the gradient expansion rely on fast precession. As two eigenvalues approach each other, $\sqrt2\,G_F|\lambda_i-\lambda_j|$ can become comparable to the other oscillation frequencies or to the wave number $k$ [Sec.~\ref{S-sec:streaming}]. To keep the rotation rate finite, we replace the inverse eigenvalue difference in the mixing and thermal terms of the equation for $W$ by
\begin{equation}
\frac{1}{d_{ij}}\ \longrightarrow\
\frac{d_{ij}}{d_{ij}^2+g_0^2+\eta^2\max_k |\lambda_k|^2},
\qquad d_{ij}=\lambda_i-\lambda_j .
\label{S-eq:gap}
\end{equation}
We set $\sqrt2\,G_F g_0$ to $0.3$ times the sum of the vacuum frequency and the magnitude of the electron thermal potential. We evaluate the vacuum frequency at $p=T_{\rm cm}$ for $|\Delta m^2|=2.5\times10^{-3}\,{\rm eV}^2$ and the thermal potential at $p=3.15T_{\rm cm}$.

In the streaming term, we combine the two projectors smoothly as the eigenvalues approach equality. For the right panel of Fig.~\ref{fig:helium} of the main text, $\eta=0.005$.

\textit{Spatial variation.} The spatial mean of $\mathcal A$ can decrease even at fixed local magnitude. We denote a spatial average by $\langle\cdot\rangle$ and the root-mean-square variation relative to the common local magnitude by $\delta_{\cal A}$. To identify nearly degenerate pairs, we also define the relative gap $r$ between the closest eigenvalues,

{
\begin{equation}
 \delta_{\cal A}=\left[1-\frac{\mathrm{tr}(\langle\mathcal A\rangle^2)}
 {\langle\mathrm{tr}(\mathcal A^2)\rangle}\right]^{1/2},\qquad
 r=\frac{\min_{i<j}|d_{ij}|}{(2\sum_k\lambda_k^2/3)^{1/2}} .
\label{S-eq:spread}
\end{equation}
}

\textit{Crossings of occupation spectra.} Two occupation spectra can cross as functions of momentum and excite additional modes~\cite{Cirigliano:2017hmk,Hansen:2020vgm}. Spectra with nearly equal integrals can differ appreciably over individual momentum intervals. For the right panel of Fig.~\ref{fig:helium} of the main text, we model this excitation by rotating the two eigenstates with the closest integrated asymmetries. The change in $\mathcal A$ under this rotation is proportional to their eigenvalue difference.

We apply this rotation when $r<0.02$ and $\delta_{\cal A}<0.003$ [Eq.~\eqref{S-eq:spread}]. Its root-mean-square angle is $\min(0.5,0.003/r)$, and its nonzero wave numbers extend to four times the fundamental wave number.

\textit{Numerical resolution.} We evolve two compositions in the right panel of Fig.~\ref{fig:helium} of the main text on both $16^3$ and $32^3$ lattices. At fixed initial volume, doubling the resolution along each axis changes \yp by less than $0.0003$ in both cases.

We repeat the evolution of eight compositions with half or a quarter of the time step in Table~\ref{S-tab:setup}. The largest change in \yp is about $0.001$. For seven of the eight compositions, all calculations agree on whether \yp lies in the observed interval.

\subsection{\texorpdfstring{Local erasure and spatial cancellation}{Local erasure and spatial cancellation}}
\label{S-sec:spatialmean}

For the composition of Fig.~\ref{fig:example} of the main text, the asymmetry decreases faster than in a uniform gas. Most of the additional loss occurs locally, even though the electron neutrino asymmetry can have opposite signs at points just $10\,{\rm m}$ apart.

To see why local erasure can be efficient, consider the damping term in Eq.~\eqref{S-eq:trace}. For $\beta=\mu,\tau$, its spatial average involves

\begin{equation}
 \big\langle |B_{e\beta}|^2\big\rangle
 =\big|\langle B_{e\beta}\rangle\big|^2
 +\big\langle |B_{e\beta}-\langle B_{e\beta}\rangle|^2\big\rangle .
\label{S-eq:localvariance}
\end{equation}

Even when the mean coherence vanishes, collisions erase the imbalance at a rate proportional to the variance. To separate this loss from spatial cancellation, we compare the common local magnitude $\sqrt{\mathrm{tr}(B^2)}$ with the magnitude of the spatial mean $\sqrt{\mathrm{tr}(\langle B\rangle^2)}$.

We consider normal ordering with $L_e=0$ and $L_\tau=-L_\mu\simeq0.02$. To isolate the growth of the initial perturbations, we omit the rotations associated with spectral crossings. In Eq.~\eqref{S-eq:gap}, we set $\eta=0$ and keep the same prescription for $g_0$. The initial perturbations grow before the first enlargement of the volume.

Near $T=4.7\,\MeV$, the root-mean-square variation of $L_{\nu_e}$ grows at about $700H$ on the $64^3$ lattice with collisions. Most of the variance comes from wavelengths between 11 and $14\,{\rm m}$.

At $T\simeq4.6\,\MeV$, $L_{\nu_e}$ has opposite signs in over a third of the pairs of sites separated by $10\,{\rm m}$ along a lattice axis.

\begin{figure}[t!]

\centering
\includegraphics{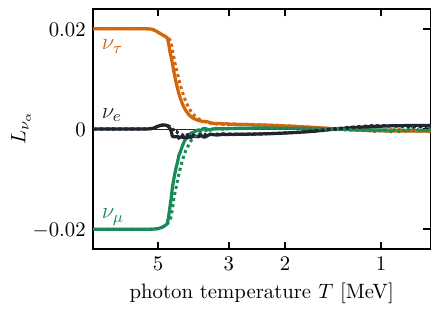}\hspace{6mm}
\includegraphics{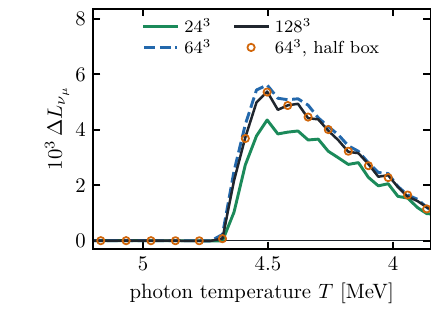}
\caption{Spatial evolution for normal ordering with the loop correction and initial $L_e=0$, $L_\tau=-L_\mu\simeq0.02$. The left panel compares the spatial mean on a $24^3$ lattice (solid) with the uniform solution (dotted) in the units of Eq.~\eqref{S-eq:L}. The right panel shows their difference $\Delta L_{\nu_\mu}$ (spatial mean minus uniform value) for several lattices. The dashed $64^3$ and black $128^3$ curves use the same initial volume. The $64^3$ circles use half that side length. The circles and the green $24^3$ curve have the same initial spacing as the black curve. At $4.5\,\MeV$, halving the spacing at fixed volume changes $\Delta L_{\nu_\mu}$ by about $5\%$. Doubling the side length at fixed spacing changes it by less than $1\%$.}
\label{S-fig:average}
\end{figure}

The magnitude of the mean muon asymmetry decreases faster than in a uniform gas. In Fig.~\ref{S-fig:average}, we vary the lattice spacing and volume independently to determine their effect on this difference $\Delta L_{\nu_\mu}$.

For the full asymmetry matrix at $T=4.4\,\MeV$ on the $128^3$ lattice, the local magnitude is smaller than in the uniform gas by $18\%$ of the initial asymmetry. Spatial cancellation accounts for a further $1.6\%$ of the initial asymmetry. Thus, about nine tenths of the additional loss occurs locally.

\section{Helium abundance and allowed asymmetries}
\label{S-sec:helium}

Two gases with the same surviving fraction $f$ in Eq.~\eqref{S-eq:survival} can produce different helium abundances. The number of neutrons left to form helium depends on the $\nu_e$ and $\bar\nu_e$ spectra at the earlier epoch when weak reactions cease to interconvert neutrons and protons efficiently.

Even if the electron neutrino asymmetry vanishes, the energy stored in the other flavors can raise the effective number of neutrino species \neff. Erasure before decoupling gives collisions time to transfer part of this energy to the electromagnetic plasma. We combine the measured helium abundance with the CMB constraint on \neff to determine the allowed initial flavor ratios in Fig.~\ref{fig:helium} of the main text.

\subsection{\texorpdfstring{Cosmological observables and bounds}{Cosmological observables and bounds}}
\label{S-sec:bounds}

An excess of $\nu_e$ favors the conversion of neutrons into protons, leaving fewer neutrons to form helium. An excess of $\bar\nu_e$ has the opposite effect. We use the evolving spectra in the weak rates with radiative, thermal, and finite-mass corrections and evolve the network of Ref.~\cite{Pitrou:2018cgg}. With a neutron lifetime of $878.4\,{\rm s}$ and a baryon-to-photon ratio of $6.109\times10^{-10}$ after electron-positron annihilation, we obtain $\yp=0.24684$ at zero asymmetry.

After electron-positron annihilation, we compute $N_{\rm eff}=(8/7)(11/4)^{4/3}\rho_\nu/\rho_\gamma$, where $\rho_\nu$ includes neutrinos and antineutrinos of all flavors and $\rho_\gamma$ is the photon energy density. We impose separate bounds on the helium mass fraction~\cite{Aver:2026dxv,Yeh:2026pil} and the radiation density inferred from the CMB~\cite{SPT-3G:2025bzu,Tristram:2025you},
\begin{equation}
 |Y_{\rm P}-0.2458|\leq 2\sigma_Y,\qquad \sigma_Y=0.0013,\qquad 2.57\leq N_{\rm eff}\leq3.29 .
\label{S-eq:cuts}
\end{equation}
The interval for \neff spans the $2\sigma$ ranges of two analyses of overlapping Planck, ACT, and SPT data. The lower limit follows from $\neff=2.81\pm0.12$ in Eq.~(73) of the first version of Ref.~\cite{SPT-3G:2025bzu} (arXiv:2506.20707v1). For the upper limit we use $\neff=3.031\pm0.130$~\cite{Tristram:2025you}, including only the statistical uncertainty. Foreground modeling contributes a separate uncertainty of $0.045$.

We evolve the nuclear network to $T_{\rm cm}=0.01\,\MeV$. The final baryon-to-photon ratio agrees with the adopted value to within $1\%$.

In three dimensions, we use the spatially averaged $\nu_e$ and $\bar\nu_e$ spectra in the neutron-proton conversion rates. For the right panel of Fig.~\ref{fig:helium} of the main text, we count each initial composition once. We classify it as allowed only if every calculation at those initial charges satisfies both bounds (Sec.~\ref{S-sec:spatialmodel}). For a uniform gas, we interpolate the helium abundance and weight each prediction by its position relative to the two intervals (Sec.~\ref{S-sec:contours}).

\subsection{\texorpdfstring{Allowed flavor ratios for normal ordering}{Allowed flavor ratios for normal ordering}}
\label{S-sec:comparison}

A small electron neutrino asymmetry at freeze-out can result from cancellation or erasure. In Eq.~\eqref{S-eq:variance}, the weighted mean $B_{ee}=\sum_j p_j b_j$ can vanish even when the $b_j$ are large. Such a cancellation requires particular flavor ratios. If collisions reduce all three $|b_j|$, a much wider range of ratios gives a small $B_{ee}$.

For normal ordering with thermal refraction alone, we recover the narrow bands near $L_e=0$ and $L_\mu=-2L_e/3$~\cite{Froustey:2024mgf,Domcke:2025lzg}. The net densities of electrons and muons change the resonance temperature through $\Delta n_\mu$ in Eq.~\eqref{S-eq:pairs}. The diagonal band shifts and the one near $L_e=0$ largely closes (Fig.~\ref{fig:helium} of the main text).

Near $L_e=0$, the initial tau asymmetry gives a large source of coherence between $\nu_e$ and $\nu_\tau$ [Eq.~\eqref{S-eq:source}]. As conversion proceeds, the tau loop prolongs the resonance [Eq.~\eqref{S-eq:feedback}]. Mixing with $\nu_\mu$ allows collisions to reduce all three asymmetries [Eq.~\eqref{S-eq:musource}]. This erasure broadens the allowed band around $L_e=0$.

To separate the effect of the loop from spatial evolution, we compare identical initial charges in a uniform gas. Both calculations include thermal refraction and the net electron and muon densities. For each of the three choices of mixing parameters in Table~\ref{S-tab:mixing}, the loop broadens the allowed range at both amplitudes.

For $\delta=0$, we also include the electroweak correction to the tau loop and thermal refraction at second order in $G_F$ (Table~\ref{S-tab:effects}). With both corrections, nearly all the allowed flavor ratios at the smaller amplitude and about $60\%$ at the larger one remain compatible with BBN and the CMB. Almost all of these ratios are excluded without the tau loop (Table~\ref{S-tab:mixing}).

\begin{table}[t!]
\begin{ruledtabular}
\begin{tabular}{ccccccc}
 & & & \multicolumn{2}{c}{$L_{\rm amp}=0.01$} & \multicolumn{2}{c}{$L_{\rm amp}=0.02$}\\
$\delta$ & $\sin^2\theta_{23}$ & $\sin^2\theta_{13}$ & Without loop & With loop & Without loop & With loop\\\hline
$0$ & 0.561 & 0.02195 & 4 & 53 & 7 & 33\\
$\pi$ & 0.561 & 0.02195 & 4 & 46 & 2 & 31\\
$212^\circ$ & 0.470 & 0.02215 & 2 & 51 & 2 & 38\\
\hline
\multicolumn{3}{l}{For $\delta=0$} & \multicolumn{2}{c}{$L_{\rm amp}=0.01$} & \multicolumn{2}{c}{$L_{\rm amp}=0.02$}\\\hline
\multicolumn{3}{l}{With the loop and both corrections} & \multicolumn{2}{c}{53} & \multicolumn{2}{c}{23}\\
\multicolumn{3}{l}{Allowed in both calculations with the loop} & \multicolumn{2}{c}{52} & \multicolumn{2}{c}{20}\\
\multicolumn{3}{l}{\quad Of these, excluded without the loop} & \multicolumn{2}{c}{48} & \multicolumn{2}{c}{19}\\
\end{tabular}
\end{ruledtabular}
\caption{Number of initial compositions satisfying both bounds in Eq.~\eqref{S-eq:cuts} in a uniform gas for normal ordering. We use the same 72 angles at both amplitudes, $\theta=1.25^\circ+5^\circ j$ and $183.75^\circ+5^\circ j$ with $j=0,\ldots,35$. We set $\sin^2\theta_{12}=0.307$. In the lower rows, the two corrections are a $3.4\%$ increase in the loop coefficient and thermal refraction at second order in $G_F$.}
\label{S-tab:mixing}
\end{table}

\subsection{\texorpdfstring{Inverted ordering}{Inverted ordering}}
\label{S-sec:ordering}

\begin{figure}[t!]
\centering
\includegraphics{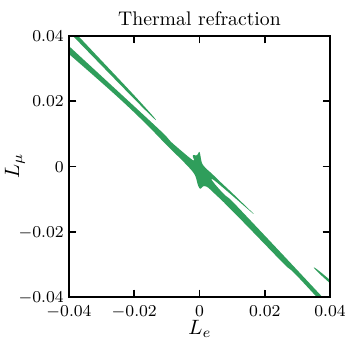}\hfill
\includegraphics{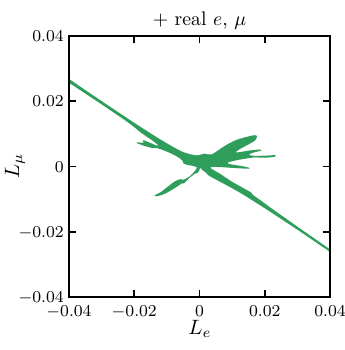}\hfill
\includegraphics{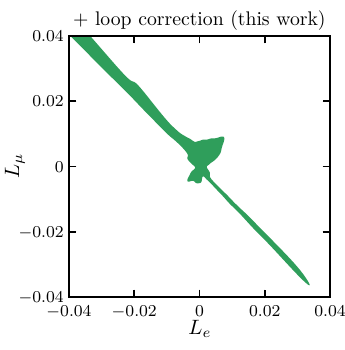}
\caption{Inverted ordering in a uniform gas with $L_\tau=-L_e-L_\mu$. Green shading shows the interpolated regions satisfying both bounds in Eq.~\eqref{S-eq:cuts}. From left to right, we use thermal refraction alone, add refraction on net electron and muon densities, and include the loop correction to neutrino self-refraction.}
\label{S-fig:inverted}
\end{figure}

The atmospheric mass splitting changes sign for inverted ordering. For the initial charges of Sec.~\ref{S-sec:feedback}, the mass and loop contributions to $r_{\tau e}$ reinforce each other once $x>0$. The large overlap of $\nu_3$ with $\nu_\tau$ makes this change important for the tau asymmetry. An imbalance in the population of $\nu_3$ decays slowly because this state has little electron flavor [Eq.~\eqref{S-eq:share}]. The median surviving fraction changes little when we include the loop (Table~\ref{S-tab:left}), and the allowed bands remain narrow (Fig.~\ref{S-fig:inverted}).

To determine how spatial variations affect the bounds for inverted ordering, we compare uniform and three-dimensional solutions with the loop correction at $0.004\lesssim L_{\rm amp}\lesssim0.019$. For 29 of the 32 compositions, the two treatments agree on whether both bounds hold.

\subsection{\texorpdfstring{Reversing the initial asymmetries}{Reversing the initial asymmetries}}
\label{S-sec:opposites}

A rotation by $180^\circ$ about the origin in Fig.~\ref{fig:helium} of the main text reverses all three flavor charges. The observed helium abundance can favor one sign even when the evolution simply interchanges neutrinos and antineutrinos. Refraction on the excess electrons required by charge neutrality can also break this symmetry during flavor conversion.

\textit{Helium production.} The standard BBN prediction $\yp=0.24684$ from Sec.~\ref{S-sec:bounds} lies above the observed central value $0.2458$. The interval in Eq.~\eqref{S-eq:cuts} allows a decrease more than twice as large as an increase. This distinction matters even for thermal refraction alone. A $\nu_e$ excess can lower the neutron fraction and leave \yp within the observed range, while interchanging the $\nu_e$ and $\bar\nu_e$ spectra leads to too much helium.

\textit{Flavor conversion.} For a real mixing matrix and zero baryon density, reversing all three charges interchanges neutrinos and antineutrinos. The tau loop respects this symmetry because $V_\tau$ in Eq.~\eqref{S-eq:tau} is linear in $\mathcal A$. The electrons that balance the proton charge add $\sqrt2\,G_F n_p$ to the potential of $\nu_e$ for either sign of $L_e$. Close to resonance, the larger contributions to the phase frequency nearly cancel. Even a baryon asymmetry eight orders of magnitude smaller than the initial flavor asymmetries can shift the onset of conversion.

To isolate the effect of the compensating electrons, we include or omit $\sqrt2\,G_F n_p$ in the refractive potential while keeping the baryon density fixed in the nuclear calculation. We use normal ordering, a real mixing matrix, and identical initial perturbations for each comparison.

For $L_{\rm amp}=0.0165$ and $L_\mu\simeq-0.73\,L_e$, both signs of $L_e$ give an excess of $\bar\nu_e$ at freeze-out. The excess is about five times larger for $L_e<0$. Without the electron contribution proportional to $n_p$, the two values of $L_{\nu_e}$ have opposite signs and agree in magnitude to within $1\%$.

At the same amplitude and $L_\mu\simeq-0.80\,L_e$, the composition with $L_e>0$ lies in the diagonal band in the right panel of Fig.~\ref{fig:helium} of the main text. Reversing the charges increases the $\bar\nu_e$ excess enough to overproduce helium. Omitting $\sqrt2\,G_F n_p$ from the potential brings the predicted abundance for $L_e<0$ back into the observed interval.

\subsection{\texorpdfstring{Rapid oscillations and the helium abundance}{Rapid oscillations and the helium abundance}}
\label{S-sec:fullcompare}

A shift in the time of flavor conversion can change how many neutrons survive to form helium. For each set of initial charges in Table~\ref{S-tab:spectra}, we use the uniform ATAO solution as a reference. In the first comparison, we resolve rapid oscillations during conversion in a uniform gas (Table~\ref{S-tab:setup}). In the second, we allow the flavor composition to vary in space within ATAO.

The full QKEs and ATAO both identify compositions for which the loop restores agreement with BBN and the CMB. For example, at $L_{\rm amp}\simeq0.006$ and $\theta\simeq295^\circ$, the two treatments predict too little helium without the correction. Including it brings both predictions into the observed interval.

With the loop correction, the median absolute difference in \yp between the two uniform solutions is comparable to the observational uncertainty. Both treatments give nearly the same radiation density (Table~\ref{S-tab:spectra}).

\begin{table}[t!]

\begin{ruledtabular}
\begin{tabular}{lcccc}
 & Initial & \multicolumn{2}{c}{Median absolute difference} & Agreement with BBN\\
Comparison & compositions & $\yp$ & $\neff$ & in one solution only\\\hline
Full QKEs and ATAO in a uniform gas & 24 & 0.0012 & 0.00023 & 6\\
Spatial and uniform evolution in ATAO & 37 & 0.0011 & 0.0010 & 9\\
\end{tabular}
\end{ruledtabular}
\caption{Helium abundance and radiation density for normal ordering with the loop correction. Each pair has identical initial charges. The last column counts compositions for which only one prediction of \yp lies in the observed interval. Both predictions of \neff satisfy the CMB bound in every pair. The first row covers $L_{\rm amp}\lesssim0.03$. The second compares a uniform gas with a $16^3$ lattice on which $\delta_{\cal A}$ exceeds $0.1$.}
\label{S-tab:spectra}
\end{table}

\begin{samepage}
\subsection{\texorpdfstring{Charged pion condensation}{Charged pion condensation}}
\label{S-sec:precision}
\par\nopagebreak
Flavor asymmetries that disappear before BBN can still affect the QCD transition. Even when the total lepton number vanishes, electric neutrality can require a charged pion condensate to balance the net charge of electrons and muons.
\par\nopagebreak
We assume adiabatic expansion and conservation of each lepton flavor number from the QCD transition until oscillations begin. For both initial compositions in Table~\ref{S-tab:pion}, the electron and muon flavor asymmetries partially cancel. The magnitude of their sum, $|L_e+L_\mu|=|L_\tau|\simeq0.14$, exceeds the condensation threshold of about $0.1$~\cite{Vovchenko:2020crk,Ferreira:2025zeu}.
\par\nopagebreak
The example in the main text uses the NuFIT 7.0 best fit for normal ordering with atmospheric data ($\delta=211^\circ$)~\cite{Esteban:2026few}. We also use the mixing parameters of Fig.~\ref{fig:helium}.
\par\nopagebreak
At the initial photon temperatures $T_{\rm i}$ in Table~\ref{S-tab:pion} (Sec.~\ref{S-sec:charges}), the radiation energy density is about five times that of a plasma with vanishing lepton asymmetries at the same temperature.
\par\nopagebreak
During flavor conversion, collisions transfer energy from neutrinos to the electromagnetic plasma. In the NuFIT 7.0 example, the photon temperature rises from $4.0$ to $4.8\,\MeV$ despite the expansion. Most of this transfer occurs before neutrino decoupling, limiting the increase in \neff.
\par\nopagebreak
Changing the mixing parameters alters the $\nu_e$ and $\bar\nu_e$ spectra at neutron freeze-out and hence the helium yield. For each choice, we find an initial composition with $\theta\simeq17^\circ$ that satisfies both bounds in Eq.~\eqref{S-eq:cuts}.
\par\end{samepage}

\begin{table}[t!]
\begin{ruledtabular}
\begin{tabular}{lccccccc}
Mixing parameters & $\theta$ & $L_e$ & $L_\mu$ & $L_\tau$ & $T_{\rm i}$ (MeV) & $\yp$ & $\neff$\\\hline
NuFIT 7.0 & $17.5^\circ$ & 0.1812 & $-0.0411$ & $-0.1401$ & 6.18 & 0.246 & 3.088\\
Fig.~\ref{fig:helium} & $17.5^\circ$ & 0.1812 & $-0.0411$ & $-0.1401$ & 6.18 & 0.251 & 3.079\\
Fig.~\ref{fig:helium} & $17.25^\circ$ & 0.1815 & $-0.0419$ & $-0.1395$ & 6.16 & 0.246 & 3.081\\
\end{tabular}
\end{ruledtabular}
\caption{Helium abundance and radiation density above the pion condensation threshold. We start in thermal equilibrium at $T_{\rm cm,i}=7\,\MeV$ with $L_{\rm amp}=0.190$ [Eq.~\eqref{S-eq:theta}]. We include the tau loop in ATAO on a $16^3$ lattice with 31 momentum points. We average the collision weights over equivalent assignments of incoming and outgoing momenta.}
\label{S-tab:pion}
\end{table}

\subsection{\texorpdfstring{Spatial variations and the helium abundance}{Spatial variations and the helium abundance}}
\label{S-sec:spatialhelium}

The collisionless QKEs reproduce both prominent peaks in the growth rate of small perturbations (Fig.~\ref{S-fig:growth}). To determine how spatial variations affect neutron freeze-out, we follow the nonlinear evolution in three dimensions with collisions (Sec.~\ref{S-sec:spatialmodel}). The $\nu_e$ and $\bar\nu_e$ spectra can differ from those of a uniform gas even when the total neutrino energy density changes very little.

The median absolute difference in \yp between spatial and uniform solutions is comparable to the observational uncertainty (Table~\ref{S-tab:spectra}). For every pair, the change in \neff is below $0.01$.

We identify 48 initial compositions in the region shaded only in the right panel of Fig.~\ref{fig:helium} of the main text. All satisfy both cosmological bounds despite large spatial variations. In each case, $\delta_{\cal A}$ exceeds $0.3$ before the photon temperature falls to $1\,\MeV$. This growth occurs without the rotations associated with spectral crossings in Sec.~\ref{S-sec:spatialmodel}.

Near the narrow diagonal band in Fig.~\ref{fig:helium} of the main text, doubling the initial side length of the cube at fixed lattice size changes \yp by a median absolute amount of $0.001$. The two calculations agree on whether \yp lies in the observed interval for 42 of 59 compositions.

For $L_{\rm amp}=0.02$ and $\theta=255^\circ$, the initial asymmetries are $(L_e,L_\mu,L_\tau)\simeq(-0.005,-0.014,0.019)$. We compare $16^3$ and $24^3$ sites in the same initial volume. The increase in \yp due to the loop is about forty times the change due to lattice refinement.

For the flavor ratio of Fig.~\ref{fig:example} of the main text ($\theta=270^\circ$), we compare all three treatments at $L_{\rm amp}\simeq0.02317$ (Table~\ref{S-tab:three}). In three dimensions, the loop raises \yp from $0.216$ to $0.244$. With the correction, all three predictions satisfy both bounds. Before flavor conversion, a muon asymmetry of this size can enhance the resonant production of sterile neutrino dark matter~\cite{Akita:2025txo}.

\begin{table}[t!]

\begin{ruledtabular}
\begin{tabular}{llcc}
Neutrino gas & Rapid oscillations & $\yp$ & $\neff$\\\hline
Uniform & Averaged & 0.245 & 3.051\\
Uniform & Resolved during conversion & 0.244 & 3.050\\
Three-dimensional ($24^3$ sites) & Averaged & 0.244 & 3.049
\end{tabular}
\end{ruledtabular}
\caption{Helium abundance and radiation density for identical initial charges $L_e=0$ and $L_\tau=-L_\mu\simeq0.02006$. All three calculations use normal ordering and include the loop correction.}
\label{S-tab:three}
\end{table}

\begin{samepage}
\subsection{\texorpdfstring{Interpolation of the cosmological bounds}{Interpolation of the cosmological bounds}}
\label{S-sec:contours}
\par\nopagebreak
To draw the green regions in Fig.~\ref{fig:helium} of the main text and Fig.~\ref{S-fig:inverted}, we interpolate between the calculated compositions. The shading omits isolated regions smaller than $0.004$ along both axes (Table~\ref{S-tab:contours}). For Table~\ref{S-tab:mixing}, we apply the bounds in Eq.~\eqref{S-eq:cuts} directly to the calculated values of \yp and \neff.
\par\nopagebreak
Reversing all initial asymmetries can change the helium abundance (Sec.~\ref{S-sec:opposites}). We use both signs without imposing symmetry under this reversal.
\par\nopagebreak
For the spatial solutions, we assign each initial composition a value of one if it satisfies the criterion in Sec.~\ref{S-sec:bounds} and zero otherwise.
\par\nopagebreak
For a uniform gas, we fit $(Y_{\rm P}-0.24684)/L_{\rm amp}$ locally as a linear function of $\theta$ and $\ln L_{\rm amp}$. We use the slopes to estimate the helium abundance at the desired composition from each nearby solution. We assign the weight $[1+\exp((z-2)/0.30)]^{-1}$, where $z$ is the larger of $|\yp-0.2458|/0.0013$ and $|\neff-2.93|/0.18$. For \neff, the center and scale are the midpoint and one quarter of the width of the interval in Eq.~\eqref{S-eq:cuts}.
\par\nopagebreak
In both cases, we average these contributions with Gaussian weights (Table~\ref{S-tab:contours}). Along narrow bands in a uniform gas, we also use Gaussian process interpolation. Near $L_e=0$ in the thermal panel for normal ordering, we fit each sign of $L_\mu$ separately.
\par\nopagebreak
To limit extrapolation, we reduce the mean far from the nearest allowed composition (Table~\ref{S-tab:contours}). We shade the region where the smoothed mean exceeds one half. We fill an enclosed gap narrower than $0.004$ along both axes only if it contains no sampled composition and the weighted mean exceeds one half throughout the gap before the distance correction.
\par\end{samepage}

\begin{table}[t!]
\begin{ruledtabular}
\begin{tabular}{lccccc}
 & \multicolumn{2}{c}{Normal ordering} & \multicolumn{2}{c}{Inverted ordering} & \\
Refraction & $(w_\theta,w_{\ln L})$ & $\phi$ & $(w_\theta,w_{\ln L})$ & $\phi$ & $10^4 w_L$ \\\hline
Thermal & $(2^\circ,0.45)$ & $4^\circ$ & $(2^\circ,0.45)$ & $4^\circ$ & 3 \\
Add net electron and muon densities & $(0.9^\circ,0.20)$ & $3^\circ$ & $(1.5^\circ,0.35)$ & $3^\circ$ & 2.2 \\
Also add the tau loop & $(1^\circ\text{ to }8^\circ,0.25\text{ to }0.45)$ & $12^\circ$ & $(2.5^\circ,0.40)$ & $5^\circ$ & 4 \\
\end{tabular}
\par\smallskip
\begin{tabular}{ll}
\multicolumn{2}{l}{\textit{Interpolation near the origin in the spatial calculation}}\\
Gaussian width in $(2\sum_\alpha\Delta L_\alpha^2/3)^{1/2}$ & $0.003$\\
Transition to $(\theta,\ln L_{\rm amp})$ & $0.005<L_{\rm amp}<0.011$\\
\multicolumn{2}{l}{\textit{Extent of the shaded regions in all panels}}\\
Distance to the nearest allowed point in $(\theta/\phi,\ln L_{\rm amp}/0.45)$ & $d_1$\\
Distance to the nearest allowed point in $(L_e,L_\mu)/0.0028$ & $d_2$\\
Interval over which we reduce the mean smoothly to zero & $1.3<\min(d_1,d_2)<2$\\
Minimum extent of an isolated shaded region along at least one axis & $0.004$\\
Width threshold along each axis for filling an unsampled gap & $0.004$
\end{tabular}
\end{ruledtabular}
\caption{Interpolation of the cosmological bounds in Eq.~\eqref{S-eq:cuts}. The widths in $\theta$ and $\ln L_{\rm amp}$ increase with distance to the ninth nearest composition. We give minima for a uniform gas and ranges for spatial solutions (normal ordering with the loop). The angle $\phi$ limits extrapolation. We smooth each charge axis with width $w_L$, reduced to $10^{-4}$ along the two narrow spatial bands.}
\label{S-tab:contours}
\end{table}

\end{document}